\documentclass[%
 reprint, %
 amsmath,amssymb,
 aps,
]{revtex4-2}

\usepackage{graphicx}%
\usepackage{dcolumn}%
\usepackage{bm}%
\usepackage{hyperref}%
\usepackage{stmaryrd}

\newcommand{\fs}[1]{\left< #1\right>}
\newcommand{\rhop}{\rho_{\mathrm{pol}}}
\newcommand{\wb}{\bar\omega}
\newcommand{\ExB}{\bm E\times\bm B}

\begin{document}

\preprint{APS/123-QED}

\title{Inhomogeneous Doppler Shift Facilitates the Collapse of Turbulent Transport in H-mode Pedestals}

\author{B. J. Frei$^{1}$}
\author{R. Bilato$^{1}$}
\author{W. Zholobenko$^{1}$}
\author{E. Fable$^{1}$}
\author{P. Ulbl$^{1}$}
\author{F. Jenko$^{1}$}
\author{the ASDEX Upgrade Team$^{2}$}

\affiliation{
 $^{1}$  Max-Planck Institute for Plasma Physics, Boltzmannstr. 2, Garching, D-85748, Germany
}
\affiliation{$^{2}$ See author list of H. Zohm et al 2024 Nucl. Fusion https://doi.org/10.1088/1741-4326/ad249d}

\date{\today}

\begin{abstract}
Full-$f$ gyrokinetic simulations of the ASDEX Upgrade H-mode show that the edge ion heat flux collapses through the cross phase, not the amplitude, while eddy decorrelation stays weak despite the strong $\ExB$ shear. The cross phase collapses where the potential spectrum leaves the Doppler resonance in the frame of the turbulent structures. In the local frame of flux-tube and reduced models, the resonance refills at the $\ExB$ flow minimum and the flux recovers. Local transport models used in fusion reactor design thus miss this mechanism, driven by an inhomogeneous Doppler shift.
\end{abstract}

\maketitle

In tokamaks, the energy confinement is limited by turbulent heat transport across the magnetic field. In the high-confinement mode (H-mode), the turbulent heat transport collapses in a narrow layer inside the separatrix, where a strongly sheared radial electric field ($E_r$) forms and a steep pressure gradient, the pedestal, builds up \cite{wagner1982,burrell1997,terry2000}. Predicting the transport across the pedestal is critical for the design of future fusion experiments, such as ITER and SPARC, and reactors, such as EU-DEMO and ARC \cite{kotschenreuther1995,doyle2007,snyder2009,federici2019,sorbom2015}. At a given binormal wavenumber $k_y$, the turbulent $\ExB$ flux of a fluctuating field (e.g., ion temperature $\tilde T_i$) is the product of the amplitudes of the field and of the fluctuating potential $\tilde \phi$, their coherence, and the sine of their cross phase $\alpha$. The $\ExB$ shear can reduce the flux through each of these factors (or a combination of them) \cite{doyle1991,conway2011,boedo2000b,tynan1994,moyer1995,carter2009,schaffner2012,kobayashi2017}. In the classical picture, the $\ExB$ shear flow decorrelates the turbulent eddies and reduces their amplitude \cite{biglari1990,hahm1995,diamond2005}. Most theoretical models and local gyrokinetic (GK) simulations are built on this picture \cite{kim2004,singh2025,shi2017}, and the reduced transport models used for predictions implement it through the local $\ExB$ shearing rate, as a quench rule \cite{kinsey2005} or in the saturation rule \cite{staebler2013}. Yet the flux can also fall through the cross phase. This route is the mechanism proposed by Terry \textit{et al.} \cite{ware1996,terry2001}, who hypothesized that the cross phase decreases faster with the shear than the amplitude. However, the strength of this mechanism is debated \cite{terry2001,kim2003}, since it depends on the assumed frequency spectrum of the potential. Assessing its relevance therefore requires the spectrum of the turbulence in the shear layer, which only self-consistent GK simulations can provide. Moreover, both the shear-decorrelation \cite{biglari1990,hahm1995} and the cross-phase \cite{terry2001,kim2003} theories rely on a local approximation, as flux-tube simulations do, and therefore neglect global effects, which are important in the steep-gradient edge region. Two questions therefore remain open: can the mechanism of Terry \textit{et al.}, rather than the decorrelation of the eddies, set the collapse of the heat transport in H-mode pedestals, and how important are global effects in this collapse?

In this Letter, we show with global, full-$f$ GK simulations in realistic geometry of the AUG H-mode edge and scrape-off layer (SOL) that the turbulent ion heat flux collapses almost entirely through the cross phase, while the amplitude of the fluctuations grows and their coherence decreases only weakly. The key difference between local and global descriptions lies in the frame in which the response of $\tilde T_i$ to the self-consistent spectrum of the potential is evaluated. Local theories and flux-tube simulations assume the local frame, which neglects the Doppler offset between the rotation of the turbulent structures and the local flow. As a result, a passive model of $\tilde T_i$ misplaces the Doppler resonance and fails to retrieve the cross phase in the $E_r$ well. In the structure frame, which averages the local flow over the structures, the same model retrieves the cross phase from the steep-gradient region into the $E_r$ well. Since the damping of shear decorrelation remains weak despite the strong H-mode shear, the collapse is set not by the decorrelation of the eddies, but by the displacement of the $\tilde\phi$ spectrum away from the Doppler resonance in the frame of the structures. The mechanism of Terry \textit{et al.} therefore operates in the H-mode pedestal, but as a global effect. Since this displacement is a Doppler offset, it requires the turbulent structures reaching a given radius to originate on one side of it \cite{garbet1994,hahm2004,gurcan2005,chu2022}, such that a strong shear alone is not sufficient for the phase collapse. The structure frame and this asymmetry are absent by construction from local theories, flux-tube simulations and the reduced transport models used to predict H-mode transport in SPARC \cite{rodriguezfernandez2020} and ITER \cite{kinsey2011}, which therefore cannot capture this mechanism. This may have implications for those predictions.

\textit{A passive model of the cross phase.} To show how the $\ExB$ flow can change the cross phase between $\tilde T_i$ and the electrostatic potential $\tilde\phi$, we model $\tilde T_i$ as a passive field, advected by an equilibrium flow $\bm V$ of binormal component $V$ (determined below) and by the fluctuating $\ExB$ flow $\bm u$ of $\tilde\phi$ across the flux-surface-averaged (FSA) radial gradient of $T_i$, $d_t\tilde T_i + \bm u\cdot\nabla\fs{T_i}_y = -\nu\tilde T_i$, with $d_t = \partial_t + \bm V\cdot\nabla$ \cite{terry2001,kim2003}. Here, $\nu$ is the rate at which the terms not retained in the model (e.g., turbulent scattering, Landau damping and collisions) damp $\tilde T_i$. We assume $\nu$ real (passive) and independent of the Doppler-shifted frequency $\wb = \omega - k_yV$ (End Matter). The model then yields the cross-spectrum $C(k_y) = \fs{\tilde T_i^*\tilde\phi}$, whose argument is the cross phase, $\alpha(k_y) = \arg C(k_y)$, and whose imaginary part carries the heat flux, 

\begin{align}
Q(k_y)\sim k_y\,\mathrm{Im}\,C(k_y) = k_y|C(k_y)|\sin\alpha. 
\end{align}
Summed over a $k_y$ band, the passive band phase, $\alpha^{(p)}_{\rm b} = \arg\sum_{\rm b}k_yC(k_y)$, reads
\begin{align}\label{eq:alphapassb}
\tan\alpha^{(p)}_{\rm b} = \frac{\fs{\nu/(\wb^2+\nu^2)}_{p_{\rm b}} }{ \fs{\wb/(\wb^2+\nu^2)}_{p_{\rm b}}}.
\end{align}
The passive model predicts that $\alpha^{(p)}_{\rm b}$ depends only on the band spectrum $p_{\rm b}(\wb)$, Eq.~(\ref{eq:pb}), i.e. the plasma-frame spectra of the modes weighted by their radial $\ExB$ power, $k_y^2P_\phi$. For strong damping, $\nu\gg|\wb|$, $\alpha^{(p)}_{\rm b}\to\pi/2$ and the flux falls through the amplitude as $1/\nu$. On the other hand, for weak damping ($\nu\ll|\wb|$), $\tan\alpha^{(p)}_{\rm b} \simeq \pi p_{\rm b}(0)/\mathcal{P}\! \left( \int d\wb\,p_{\rm b}(\wb)/\wb \right)$, with $\mathcal{P}$ the principal value. As a consequence, only the components of $\tilde \phi$ at rest ($\wb\simeq0$) in the frame of the flow $V$ carry a net flux (End Matter), when the resonance is filled $p_{\rm b}(0) > 0$. On the other hand, when the resonance is emptied $p_{\rm b}(0)\simeq0$, the phase collapses, $\alpha^{(p)}_{\rm b}\to0$ with the spectrum on the electron side, $\wb>0$ ($\alpha^{(p)}_{\rm b}\to \pi$ otherwise with $\wb<0$). To measure the power at resonance, we define the depletion $\delta = \pi W p_{\rm b}(0)$, with $W$ the width of $p_{\rm b}$. 

\textit{Local and structure frames.} To assess the importance of global effects, we analyze the fluctuations in two different frames (End Matter): the \textit{local} frame, moving with the FSA $\ExB$ flow, and the \textit{structure} frame, moving with the rotation weighted by the fluctuation power along the flux surface and averaged over the radial extent of a turbulent structure. The {local} and {structure} frame move with the binormal velocities $V_\ell$ and $V_s$, respectively, and defined by
\begin{equation}
\label{eq:frames}
\begin{aligned}
V_\ell &= -\frac{r}{q}\,\Omega_\zeta^0, & \Omega_\zeta^0 &= -\partial_\psi\fs{\Phi}_y,\\
V_s &= -\frac{r}{q}\,\Omega_s, & \Omega_s(r) &= \frac{\int dr'\,C_\phi(r,r')\,\Omega_\zeta^{pw}(r')}{\int dr'\,C_\phi(r,r')},
\end{aligned}
\end{equation}
being $\Omega_\zeta^{pw}$ the power-weighted rotation of the field-line label, Eq.~(\ref{eq:Ompw}), and $C_\phi(r,r')$ the measured radial correlation of $\tilde\phi$. Here, $\Phi$ is the equilibrium electrostatic potential. If $\Phi$ is a flux function, a structure without intrinsic frequency is at rest in the local frame on every flux surface. In steep H-mode pedestals, however, $\Phi = \Phi(\psi,\theta_s)$, such that no single velocity removes the Doppler shift at every $\theta_s$, and the structures, of finite radial extent, sample the flow over several radii. A rigid structure rotating at $\Omega_s$ is at rest in the structure frame. The local frame is the one assumed in local models (e.g., flux-tube simulations), where $V_s = V_\ell$, while the structure frame retains the global effects from the finite radial and poloidal extent of the turbulent structures. A frequency measured in the local frame is related to the one in the structure frame by $\wb_\ell = \wb_s + k_y(V_s - V_\ell)$. The measured cross-spectrum $C(k_y)$, and hence $\alpha(k_y)$ and $Q(k_y)$, is independent of the frame, since a Doppler shift only relabels the frequencies, whereas the band spectrum $p_{\rm b}(\wb)$, and hence $\delta$ and $\alpha^{(p)}_{\rm b}$, depends on it. The frame thus sets where the resonance, $\wb = 0$, lies in the spectrum. To obtain $\alpha_b^{(p)}$, the knowledge of $p_{\rm b}(\wb)$ is required. While previous theories prescribed it, we obtain it directly from self-consistent full-$f$ simulations below. 

\textit{Conditions for the phase collapse.} Three necessary conditions are required for the phase to collapse ($\alpha^{(p)}_{\rm b}\to0$), given $p_b(\wb)$ width $W$ and center $\wb_0$ of the spectrum. (i) The spectrum $p_b(\wb)$ is displaced by more than its width, $|\wb_0|\gtrsim W$, such that $\delta\ll1$. (ii) The damping is weak compared with the displacement, $\nu\ll|\wb_0|$. If not, $\nu$ broadens the spectrum and, for $\nu\gtrsim|\wb_0|$, fills the resonance such that $\alpha^{(p)}_{\rm b}\to\pi/2$. (iii) The displacement is towards the electron diamagnetic direction, $\wb_0 > 0$. For a Lorentzian, conditions (i)--(iii) combine into $\wb_0\gg\nu+W$. If the displacement of the spectrum is caused by the $\ExB$ flow shear (see End Matter), it is then the Doppler offset of structures born at radii $r_0$ different from the radius $r$ where they are observed. Conditions (i)--(iii) therefore require a Doppler spread $D_\Omega$, i.e. the spread of the Doppler shifts over the birth radii, larger than the intrinsic width $W_0$ of the spectrum and than the damping, $D_\Omega\gtrsim W_0$ and $D_\Omega\gg\nu$, \textit{and} birth radii asymmetric around $r$ by at least their own spread $\sigma_r$, i.e. $\fs{r_0 - r}_{r_0} \gtrsim \sigma_r$. It is thus the asymmetry of the birth radii, and not the strength of the shear, that sets the collapse: a symmetric birth radii, as in radially homogeneous flux-tube simulations, only broadens the spectrum and acts as an additional damping, such that the shear reduces the flux through the amplitude, as in the quench rules of reduced models \cite{kinsey2005}. Overall, the phase collapse is set by the displacement of the spectrum relative to $\nu + W$, whatever its origin.

\begin{figure}
\includegraphics[width=\columnwidth]{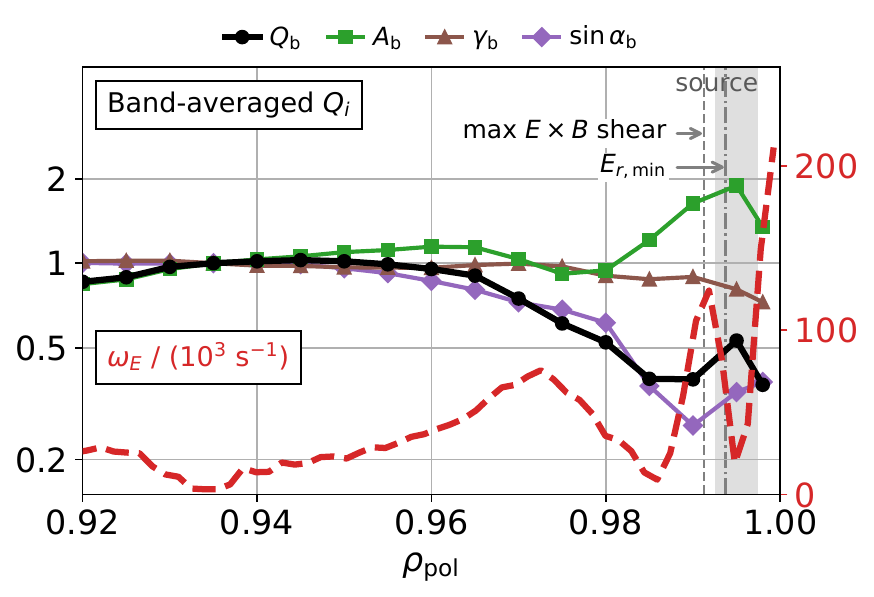}
\caption{\label{fig:1} Band averaged ion heat flux $Q_{\rm b}$ (black) and its factors, Eq.~(\ref{eq:decomp}), the amplitude $A_{\rm b}$ (green), the coherence $\gamma_{\rm b}$ (brown) and $\sin\alpha_{\rm b}$ (purple), each normalized to its value at $\rhop = 0.935$ (left axis, logarithmic); red dashed: $\ExB$ shearing rate $\omega_E = |\partial_r(\fs{E_r}/\fs{B})|$ (right axis). Vertical lines: maximum $\ExB$ shear (dashed) and $E_r$ minimum (dash-dot); grey band: density source.  A $k_y$ band of $k_y\rho_s\in[0.05,0.5]$, carrying approximately $90 \%$ of the flux, is chosen to evaluate Eq.~(\ref{eq:decomp})}
\end{figure}

\textit{Simulation results.} To test whether the phase collapse conditions are met in an H-mode pedestal where the spectrum, the damping and the frame are set self-consistently by the turbulence and the role of global effects, we simulate a time slice ($t = 3.21$~s, after the L--H transition at $2.78$~s) of the favorable-drift, deuterium, lower single-null AUG discharge \#36983 \cite{plank2023,frei2026drift} with the electromagnetic, collisional, full-$f$ GK code \texttt{GENE-X} \cite{michels2021,frei2025vspec,frei2025,frei2026drift,frei2026prelh}, in diverted geometry across the separatrix into the SOL (End Matter). At quasi-steady state, the simulated density and ion temperature profiles at the outboard midplane (OMP) agree with the measurements within the experimental uncertainty, the self-consistent $E_r$ well also agrees with the measurements, with a minimum around $-20$~kV/m at the OMP, and the simulated power crossing the separatrix, $P_{\rm sep} \simeq 1.23$~MW, is close to the experimental net input power, $1.13$~MW (Fig.~\ref{fig:1}). A detailed validation will be reported in a companion paper. Most importantly, the turbulent (non-axisymmetric) $\ExB$ heat flux, mostly conductive and similar for electrons and ions, collapses across the inner shear layer, from $\rhop \simeq 0.98$ as the $\ExB$ shearing rate rises towards its maximum at $\rhop \simeq 0.99$ (Fig.~\ref{fig:1}). The total power across the pedestal is then carried by the diamagnetic flux, such that the pedestal transport is limited to the neoclassical level.

Fig.~\ref{fig:1} shows the $k_y$ band-averaged ion heat (conductive) flux $Q_{\rm b}$, defined by \cite{powers1974,frei2025}

\begin{equation}
\label{eq:decomp}
Q_{\rm b} = \sum_{k_y\in{\rm b}} k_y\,\mathrm{Im}\,C(k_y) = A_{\rm b}\,\gamma_{\rm b}\,\sin\alpha_{\rm b},
\end{equation}
with $A_{\rm b} = \sum_{\rm b}k_y\sqrt{P_TP_\phi}$ the band amplitude, $\gamma_{\rm b} = \sum_{\rm b}k_y|C|/A_{\rm b}$ the band coherence and $\sin\alpha_{\rm b} = \sum_{\rm b}k_y\,\mathrm{Im}\,C/\sum_{\rm b}k_y|C|$, such that the band phase is $\alpha_{\rm b} = \arg\sum_{\rm b}k_yC$. Note that the split is exact. Figure~\ref{fig:1} shows the radial profiles of the factors of Eq.~(\ref{eq:decomp}): the flux falls through the cross phase $\alpha_{\rm b}$, while the coherence $\gamma_{\rm b}$ decreases only weakly and the amplitude $A_{\rm b}$ grows towards the separatrix. The growth of $A_{\rm b}$ reflects the larger fluctuation levels driven by the steep pressure gradient of the pedestal. At the outboard midplane, the normalized fluctuation levels increase radially and peak at the separatrix. The cross phase collapses as the $\ExB$ shear rises across the inner shear layer, and reaches its minimum near the shear maximum. In the $E_r$ well, the cross phase \textit{remains collapsed} although the local shearing rate falls around the minimum of $E_r$. Since $A_{\rm b}$ grows and $\gamma_{\rm b}$ decreases only weakly, the flux is not quenched through the amplitude reduction by shear decorrelation assumed in reduced transport models \cite{kinsey2005,staebler2013}, but by the cross phase. We show below that the measured spectrum of the potential satisfies conditions (i)--(iii) ony in the structure frame, highlighting the importance of global effects.

\begin{figure}
\includegraphics[width=\columnwidth]{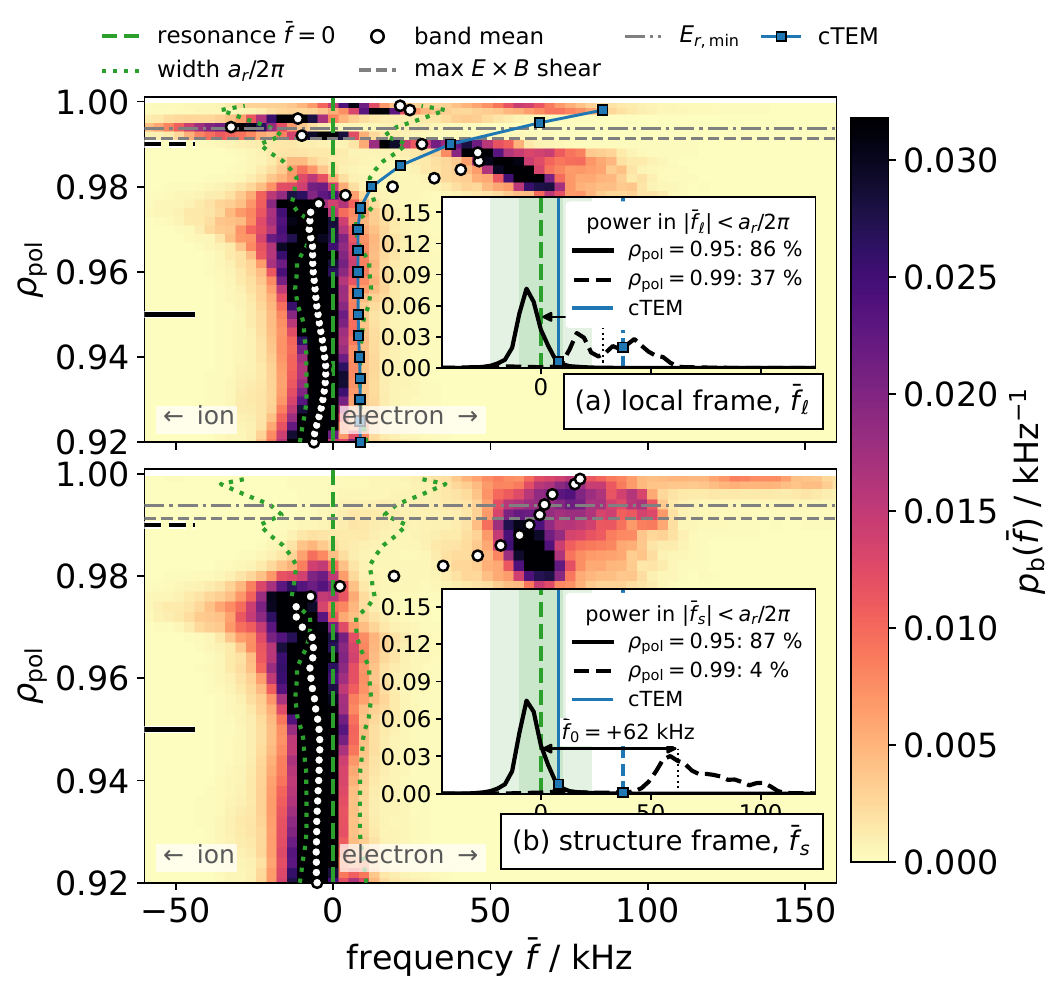}
\caption{\label{fig:spectrum} Band spectrum $p_{\rm b}(\bar f)$ of the potential, $k_y\rho_s\in[0.1,0.25)$, $\bar f = \wb/2\pi$, in (a) the local and (b) the structure frame, each row normalized to unit integral; $\bar f > 0$ is the electron diamagnetic direction. Dots: band mean; green: resonance $\bar f = 0$ (dashed) and its width $a_r/2\pi$ (dotted); squares: linear cTEM frequency \cite{frei2025}. Insets: cuts at $\rhop = 0.95$ (solid) and $0.99$ (dashed), with the fraction of the band power within the resonance width and the band mean $\bar f_0$. Horizontal lines: maximum $\ExB$ shear (dashed) and $E_r$ minimum (dash-dot).}
\end{figure}

\begin{figure}
\includegraphics[width=\columnwidth]{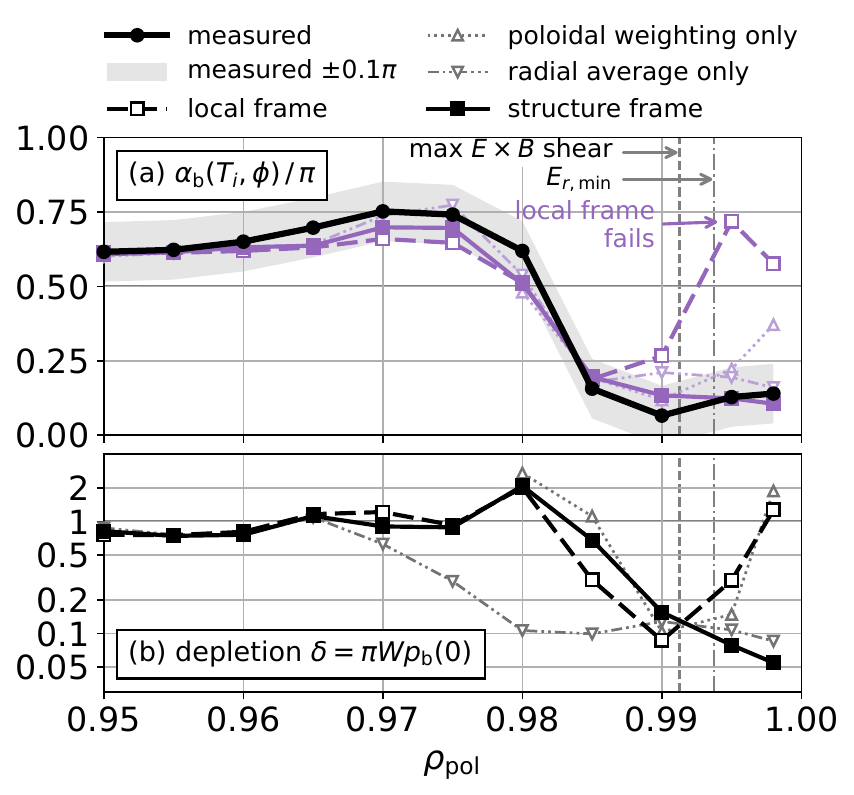}
\caption{\label{fig:phase} (a) Band cross phase $\alpha_b$: measured (black; grey band: $\pm0.1\pi$) and passive at the measured damping, in the local (open squares) and structure (filled squares) frames. (b) Depletion of the resonance, $\delta = \pi Wp_{\rm b}(0)$, in the same frames; $\delta = 1$ for a centered Lorentzian. Vertical lines as in Fig.~\ref{fig:1}.}
\end{figure}

\textit{The measured spectrum leaves the resonance only in the structure frame.} In general, $p_{\rm b}(\wb)$ is not a prescribed spectrum, as assumed in previous analytical models \cite{terry2001,kim2003}: the exact form of $p_{\rm b}(\wb)$ results from the nonlinear dynamics of the turbulence in the shear layer. Rather than assuming it, we therefore measure it directly in the validated simulations. Figure~\ref{fig:spectrum} displays the radial profile of $p_{\rm b}$ obtained at quasi-steady state in (a) the local and (b) the structure frame. The frame is, however, not a free parameter: it is the flow $\bm V$ that advects $\tilde T_i$, constructed \textit{a priori} from the measured correlation and rotation. Inside the edge ($\rhop \lesssim 0.98$), $p_{\rm b}(\wb)$ is centered on the resonance in both frames, such that nearly $90\,\%$ of the band power is within the resonance width, $|\bar w| < a_r$ ($a_r$ is the measured damping rate, Fig.~\ref{fig:damping}). In this region, the measured phase $\alpha_b$ is close to $\pi/2$ and the depletion is unity ($\delta \simeq 1$), as shown in Fig.~\ref{fig:phase}. For $\rhop \gtrsim 0.98$, $p_{\rm b}(\wb)$ moves to the electron diamagnetic side ($\wb > 0$), the depletion drops, and the phase collapses, reaching its lower values within the inner shear layer (see Fig.~\ref{fig:phase}). In the $E_r$ well, the two frames differ: in the local frame, the spectra return across the resonance, whereas in the structure frame, $p_{\rm b}(\wb)$ remains on the electron side, with almost no power within the resonance width (insets of Fig.~\ref{fig:spectrum}). In the local frame, the resonance therefore refills in the $E_r$ well and the depletion returns to large values $\delta \sim 1$, whereas in the structure frame it remains small, $\delta \ll 1$ (Fig.~\ref{fig:phase}b). The resonance is thus emptied where the phase collapses, provided that the temperature is advected with $V_s$ rather than the local flow $V_\ell$, which we test below.

\textit{The passive response collapses only in the structure frame.} The measured damping $a_r$, obtained by inverting the passive model, agrees with the turbulent scattering of the temperature and is much larger than the kinetic rate of Landau damping and collisions, such that condition (ii) holds (End Matter, Fig.~\ref{fig:damping}). At this damping, $\alpha_b^{(p)}$ retrieves the measured $\alpha_b$ in the structure frame across the whole pedestal including the $E_r$ well (Fig.~\ref{fig:phase}a). However, when measured in the local frame, $\alpha_b^{(p)}$ fails to retrieve $\alpha_b$ in the $E_r$ well, with $\alpha_b^{(p)} \sim 0.7\pi > \alpha_b \sim 0.13\pi$. The collapse of the phase follows the depletio shown in Fig.~\ref{fig:phase}b: in the structure frame it falls from $\delta\simeq1$ to $0.05$ across the inner shear layer and in the $E_r$ well, whereas in the local frame it returns to $\delta \sim 1.27$ inside the $E_{r}$ well. Therefore, the local frame fails to reproduce the depletion and the measured phase $\alpha_b$. Local theories and flux-tube simulations assume the local frame by construction, with a flow linear across the domain and a mean potential that is a flux function. In this limit, the structure frame reduces to the local one. They would thus misplace the resonance in the $E_r$ well even with the correct spectrum, since predicting the cross phase there requires the flow profile across the structures, which only global, self-consistent simulations, such as the present ones, retain.

\begin{figure}
\includegraphics[width=\columnwidth]{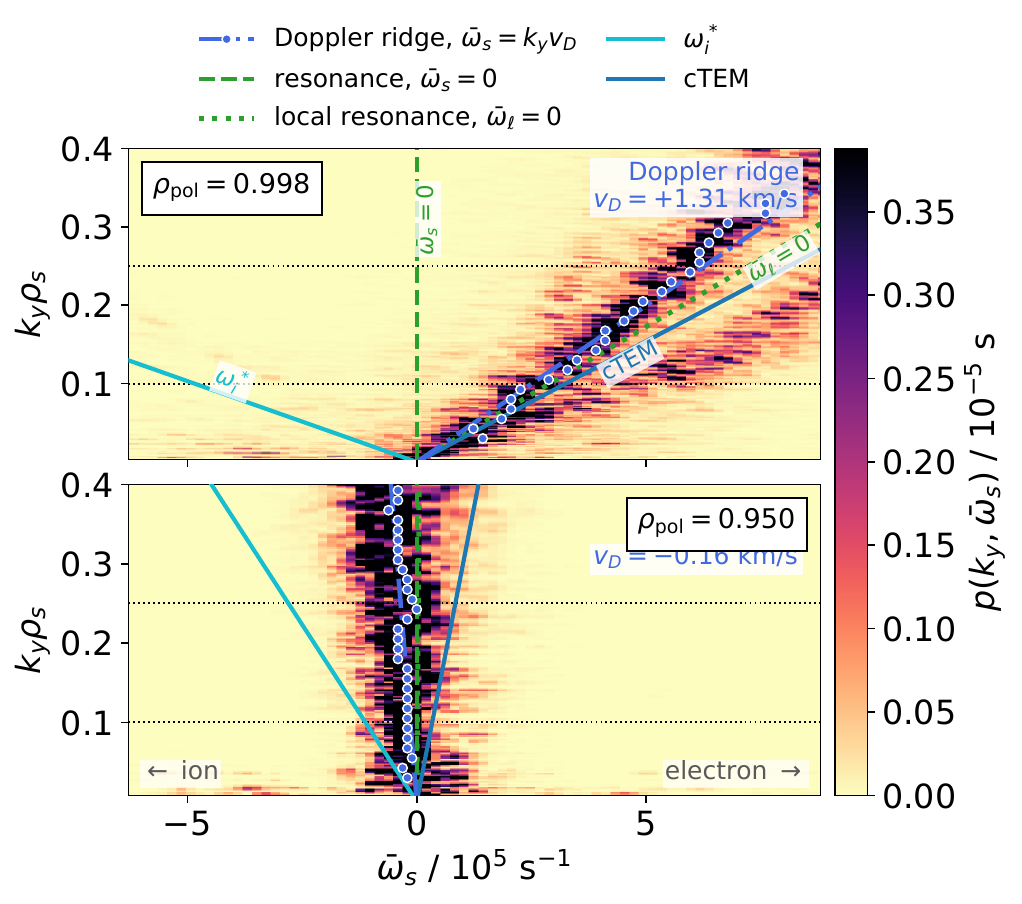}
\caption{\label{fig:dispersion} Dispersion of the potential in the structure frame at $\rhop = 0.998$ (top) and $0.95$ (bottom): frequency distribution $p(k_y,\bar\omega_s)$ of each mode (End Matter). Circles: measured ridge; dash-dot: Doppler line $\bar\omega_s = k_yv_D$ fitted to it; green: resonance of the structure (dashed) and local (dotted) frames. Cyan: ITG frequency $\omega_i^* = k_y\nabla_rT_i/(eB)$; blue: cTEM estimate \cite{frei2025}. Dotted horizontals: the band of Fig.~\ref{fig:spectrum}.}
\end{figure}

\textit{The displacement is a Doppler offset.} The displacement of $p_{\rm b}(\wb)$ in Fig.~\ref{fig:spectrum} can result either from an intrinsic frequency of the turbulence or from a Doppler offset. In the structure frame, the offset is close to the collisionless trapped-electron-mode (cTEM) estimate (see inset of Fig.~\ref{fig:spectrum}a), which would point to an intrinsic frequency. However, the frequency distribution (or dispersion) of the potential, shown in Fig.~\ref{fig:dispersion}, rules this out. To measure the propagation of the potential, we fit the peak frequency of each $k_y$ mode in the structure frame, $\bar\omega_s^{\rm pk}(k_y) = \arg\max_{\bar\omega_s} p(k_y,\bar\omega_s)$, by a line through the origin, $\bar\omega_s = k_y v_D$, such that $v_D = \sum_{k_y \in b} k_y \bar\omega_s^{\rm pk}(k_y)/\sum_{k_y \in b} k_y^2$ is the velocity of the potential relative to the structure frame. Note that a linear flux-tube calculation finds the ITG mode dominant in the edge, $\rhop \lesssim 0.96$, a transition to the TEM for $0.965 \lesssim \rhop \lesssim 0.985$, and the ITG mode again from the shear maximum into the $E_r$ well, $\rhop \gtrsim 0.99$. At $\rhop = 0.95$, where the two frames nearly coincide: the potential propagates slowly in the ion direction ($v_D< 0$), consistent with the ITG mode. At $\rhop = 0.998$, $v_D$ is in the electron direction instead ($v_D > 0$), whereas the linear mode there is again ITG. The potential propagates almost with the local flow, close to the resonance of the local frame ($\wb = 0$), which it therefore refills with $\delta \sim 1.27$, and recovers the phase (Fig.~\ref{fig:phase}). At $\rhop = 0.998$, $v_D$ nearly equals the offset between the two frames, $V_\ell - V_s$. The displacement of $p_{\rm b}$ in the structure frame in the $E_r$ well, $k_yv_D \simeq k_y(V_\ell - V_s)$, is therefore not an intrinsic frequency, but the Doppler offset between the local flow and the structure frame.

\textit{Conclusions.} Global, full-$f$ GK simulations of the AUG H-mode edge and SOL show that the turbulent ion heat flux collapses in the pedestal through the cross phase, while the fluctuation amplitude grows. The phase collapses where the spectrum of the potential leaves the Doppler resonance in the frame of the turbulent structures. Evaluated on the measured spectrum and damping, a passive response retrieves the measured phase across the whole pedestal only in this frame, whereas in the local frame the resonance refills in the $E_r$ well. The local frame fails because the structures extend radially across the shear layer and carry a poloidally non-uniform power, such that they are advected by the $\ExB$ flow averaged over their extent: in the $E_r$ well, the displacement of the spectrum is the Doppler offset between this flow and the local one. Since the measured damping stays weak and the phase stays collapsed in the $E_r$ well, where the local shear falls, the collapse is set not by the shear decorrelation assumed in reduced transport models \cite{kinsey2005}, but by the inhomogeneity of the Doppler shift across the structures, a radially and poloidally global effect. Local theories \cite{terry2001,kim2003}, flux-tube simulations and transport models reduce the structure frame to the local one ($V_s = V_\ell$), with a linear flow and symmetric birth radii, such that the $\ExB$ shear only broadens the spectrum, driving the phase towards $\pi/2$ and reducing the flux only through the amplitude. Predicting the phase collapse driven by the $\ExB$ flow shear therefore requires global GK simulations which retain the inhomogeneity and curvature of the flow across the structures and the poloidal asymmetry of the mean potential. Yet projections of the pedestal transport in ITER \cite{kinsey2011} and in devices operating near the L--H threshold, such as SPARC \cite{creely2020,hughes2020}, rely on local transport models \cite{staebler2013,rodriguezfernandez2020}, which tie the transport reduction to the local shearing rate and thus miss the global effect identified here. Such models would predict the turbulent transport to recover in the $E_r$ well, where the local shear weakens while the cross phase remains collapsed. Because the core profiles are stiff, the pedestal height sets them \cite{kotschenreuther1995,doyle2007}, so that this bias propagates to the predicted core temperature and density, and hence to the fusion gain. Together with the cross-phase collapse observed at the L--H transition \cite{moyer1995,zholobenko2026}, these results indicate that the cross phase, often overlooked in favor of the shear strength, plays a central role both in accessing the H-mode and in sustaining its pedestal. 

\textit{Acknowledgments.} The authors thank C. Angioni for fruitful discussions. This work has been carried out within the framework of the EUROfusion Consortium, funded by the European Union via the Euratom Research and Training Programme (Grant Agreement No 101052200 — EUROfusion). Views and opinions expressed are however those of the author(s) only and do not necessarily reflect those of the European Union or the European Commission. Neither the European Union nor the European Commission can be held responsible for them. The authors used Claude (Anthropic) to assist with language editing, the verification of bibliographic references and with the preparation of the figure scripts. All scientific content, analyses and conclusions were produced and checked by the authors, who take full responsibility for the manuscript.

\appendix
\section{End Matter} \label{sec:endmatter}

\textit{Simulation setup.} The simulation uses the magnetic equilibrium reconstructed by IDE \cite{fischer2016} at $t = 3.21$~s and evolves deuterium ions and electrons, with realistic mass ratio. The details of the \texttt{GENE-X} GK full-$f$ model can be found in \cite{frei2025vspec}. The numerical domain covers $\rhop = 0.9$--$1.047$ with $32$ poloidal planes. The boundary treatment is the one of Ref.~\cite{frei2026drift}: in a buffer region at the inner and outer boundaries, the distribution functions relax to Maxwellians of fixed density and temperatures, the fields vanish and Neumann conditions apply to the flux variables, such that the simulation is effectively flux-driven, with adaptive sources, while the profiles evolve freely in between. The boundary values are $n = 2.6\times10^{19}$~m$^{-3}$, $T_i = 481$~eV and $T_e = 750$~eV at $\rhop = 0.9$, and $n = 0.3\times10^{19}$~m$^{-3}$ and $T_i = T_e = 35$~eV at the outer boundary. An axisymmetric density source, Gaussian in $\rhop$, centered at $0.995$ and of width $0.0025$, mimics the ionization of neutrals and injects $2.8\times10^{22}$~s$^{-1}$ ions and electrons at constant energy \cite{frei2026prelh}. The simulation runs for $\simeq6.1$~ms to reach quasi-steady state. 

\textit{Definitions.} The fluctuations $\tilde g = \tilde g(k_y,t)$ are the Fourier coefficients of $g - \fs{g}_y$ on one poloidal plane. Here, $\fs{\cdot}_y$ denotes the average over the straight-field-line angle $\theta_s$, and $k_y = m/r$ the binormal wavenumber with $r$ the effective radius of the surface. The averages $\fs{\cdot}$ are ensemble averages and run over time and toroidal planes. We define the power spectrum $P_g = \fs{|\tilde g|^2}$. 

\textit{Passive model.} Fourier transforming the passive model in time on a given flux surface, with $\wb = \omega - k_y V$ the Doppler-shifted frequency and $\omega$ the laboratory frequency, yields
\begin{equation}\label{eq:passive}
\tilde T_i(k_y,\wb) = H(k_y,\wb)\,\tilde \phi(k_y,\wb), \qquad H = \frac{G(k_y)}{\wb + i\nu},
\end{equation}
with $G(k_y) = G_0 k_y$ and $G_0 = |\partial_x T_i|/B$ ($\partial_x = |\nabla\psi|\partial_\psi$). Eq.~(\ref{eq:passive}) can be satisfied exactly by a complex, frequency-dependent $\nu(k_y,\wb)$. We assume a passive response such that $\nu$ is real, positive and independent of $\wb$, i.e. $\nu = \nu(k_y) > 0$. Note that $\nu(k_y)> 0 $ can be associated with turbulent diffusion, Landau damping and collisions, which decorrelate the temperature fluctuations at rates that depend on the wavenumbers. With Eq.~(\ref{eq:passive}), the cross-spectrum $C(k_y,\wb) = \fs{\tilde T_i^*(k_y,\wb)\tilde \phi(k_y,\wb)}$ becomes
\begin{equation}\label{eq:Ckywb}
C(k_y,\wb) = G(k_y)\,S_\phi(k_y,\wb)\,\frac{1}{\wb - i\nu},
\end{equation}
with $S_\phi$ the frequency spectrum of $\tilde \phi$. We remark that the part of $\tilde T_i$ uncorrelated with $\tilde \phi$, not retained in the passive model, does not contribute to the cross-spectrum. Integrating Eq.~(\ref{eq:Ckywb}) over $\wb$ yields
\begin{equation}\label{eq:intwbCkywb}
k_y C(k_y) = k_y G(k_y)\,P_\phi(k_y)\left<\frac{1}{\wb - i\nu}\right>_p,
\end{equation}
with $P_\phi(k_y) = \int d\wb\,S_\phi/(2\pi)$ and $\fs{f}_p$ the average over the frequency distribution $p(k_y,\wb) = S_\phi/(2\pi P_\phi)$. Summing Eq.~(\ref{eq:intwbCkywb}) over the $k_y$ band, we obtain Eq.~(\ref{eq:alphapassb}). From Eq.~(\ref{eq:intwbCkywb}), the heat flux carried at $k_y$ is $Q(k_y) \sim k_y\,\mathrm{Im}\,C(k_y)$, i.e. the imaginary part of Eq.~(\ref{eq:intwbCkywb}) carries the flux, with the passive phase given by Eq.~(\ref{eq:alphapassb}) at a single $k_y$, with $p$ in place of $p_{\rm b}$. For strong damping ($|\wb|\ll\nu$), $C(k_y)\simeq GP_\phi(i/\nu + \fs{\wb}_p/\nu^2)$, such that $\tan(\pi/2 - \alpha^{(p)}) = \fs{\wb}_p/\nu$ and $\alpha^{(p)}\to\pi/2$. As a consequence, a strongly damped $\tilde T_i$ (e.g. by shear decorrelation) has the most transporting phase ($\sin \alpha^{(p)} \sim 1$), but its flux falls as $Q(k_y)\sim k_yGP_\phi/\nu$. For weak damping, $\nu\to0^+$,
\begin{equation}\label{eq:weakdamping}
C(k_y) = G(k_y)P_\phi(k_y)\left[\mathcal{P}\!\!\int\! d\wb\,\frac{p(k_y,\wb)}{\wb} + i\pi p(k_y,0)\right],
\end{equation}
such that $\tan\alpha^{(p)}(k_y) = \pi p(k_y,0)/\mathcal{P}\!\int d\wb\,p(k_y,\wb)/\wb$ and $Q(k_y)\sim k_yGP_\phi\,\pi p(k_y,0)$. 

Summing Eq.~(\ref{eq:intwbCkywb}) over the $k_y$ band, $\sum_{\rm b}k_yC(k_y) = G_0c_{\rm b}\fs{1/(\wb - i\nu)}_{p_{\rm b}}$, with $c_{\rm b} = \sum_{\rm b}k_y^2P_\phi$ and
\begin{equation}
\label{eq:pb}
p_{\rm b}(\wb) = \frac{1}{c_{\rm b}}\sum_{\rm b}k_y^2P_\phi\,p(k_y,\wb) = \frac{1}{c_{u_r}}\sum_{\rm b}S_{u_r}(k_y,\wb),
\end{equation}
being the normalized plasma-frame spectrum of the radial $\ExB$ velocity, $c_{u_r} = 2\pi\sum_{\rm b}P_{u_r}$, which yields Eq.~(\ref{eq:alphapassb}).

For a Lorentzian, $p_{\rm b} = L_W(\wb - \wb_0)$, the average is then $\fs{1/(\wb - i\nu)}_{p_{\rm b}} = 1/[\wb_0 - i(W+\nu)]$, such that $\tan\alpha^{(p)}_{\rm b} = (W + \nu)/\wb_0$ and $\delta = 1/[1+(\wb_0/W)^2]$. In the strong damping limit ($\nu \gg \wb_0$), $\alpha^{(p)}_{\rm b}\to\pi/2$. Similarly, if the spectrum is broadened ($W\gg|\wb_0|$), $\alpha^{(p)}_{\rm b}\to\pi/2$ and $W$ acts as a damping. In these cases, the flux falls through the amplitude \cite{kim2003}. On the other hand, if the spectrum is displaced from the resonance by more than its width and the damping, $\wb_0\gg\nu+W$, the phase collapses, $\alpha^{(p)}_{\rm b}\to0$, even at fixed fluctuation amplitude \cite{terry2001} and the resonance is emptied, $\delta\ll1$. However, $p_{\rm b}$ is in general not a Lorentzian and needs to be determined.

\begin{figure}
\includegraphics[width=\columnwidth]{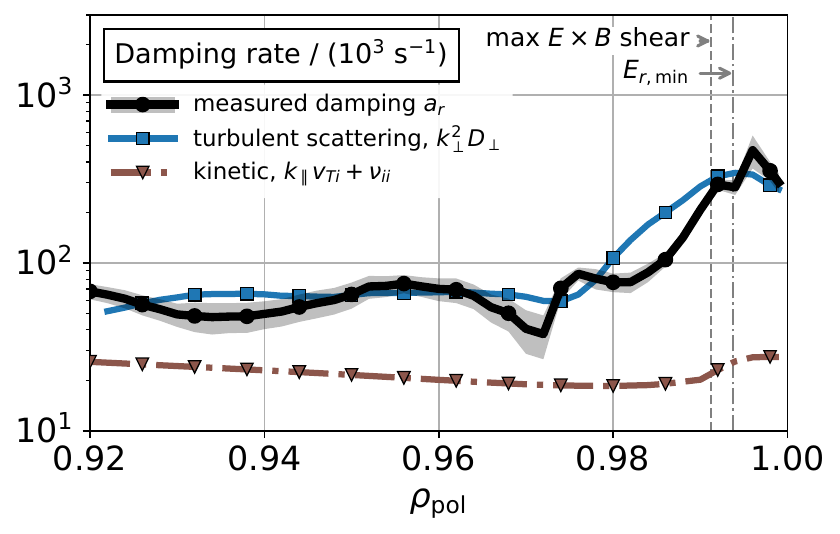}
\caption{\label{fig:damping} Measured damping $a_r$ of the temperature response in the structure frame (black; shading: one standard deviation of a bootstrap over mode groups), compared with the turbulent scattering $k_\perp^2D_\perp$ (blue) and the kinetic rate $k_\parallel v_{Ti}+\nu_{ii}$ (brown), $k_y\rho_s\in[0.1,0.25)$. Vertical lines as in Fig.~\ref{fig:1}.}
\end{figure}

\textit{Damping rate.} The passive model requires the damping rate $\nu$. Inverting Eq.~(\ref{eq:passive}) gives exactly $\nu = -i(G/H - \wb)$, with $H = \fs{\tilde T_i\tilde \phi^*}/S_\phi$ measured in the simulations. Fitting its real part linearly in $\wb$, $\nu_r = a_r + b_r\wb$, we take the frequency-independent part $a_r$ as the measured damping. Figure~\ref{fig:damping} compares $a_r$ with the turbulent scattering of the temperature, $k_\perp^2D_\perp$ \cite{dupree1966}, and with the kinetic rate $k_\parallel v_{Ti} + \nu_{ii}$ of Landau damping and ion-ion collisions. The turbulent scattering is evaluated with $D_\perp = (\sum_k |u_k|^2/k_\perp^2)^{1/2}$ the root-mean-square $\ExB$ stream function, $u_k$ the radial $\ExB$ velocity of mode $k$, $k_\perp^2 = k_y^2 + L_r^{-2}$ and $L_r$ the radial correlation length of $\tilde \phi$. The measured damping agrees well with the turbulent scattering, whereas the kinetic rate is much smaller than $a_r$. Condition (ii) therefore holds, such that the broadening from the damping rate is subdominant, and the collapse is set by the displacement of the spectrum, condition (i).

\textit{Plasma Frames Definitions.} The Doppler shifted plasma-frame frequency $\wb = \omega - k_yV$ is defined with respect to an equilibrium flow of binormal component $V$, associated with either the \textit{local} or the \textit{structure} frame. We write the magnetic field $\bm B = \nabla\zeta\times\nabla\psi$, with $\zeta = \xi - q(\psi)\theta_s$ the field-line label and $\xi$ the geometrical toroidal angle, and define the binormal coordinate $y = -(r/q)\,\zeta = r\theta_s - (r/q)\,\xi$. On a poloidal plane (at fixed $\xi$), $y = r\theta_s$ and $k_y = m/r$, while a flute structure of toroidal mode number $n$, $f\propto e^{-in\zeta} = e^{ik_yy}$, has $k_y = nq/r$, i.e. $m = nq$. If the equilibrium (time- and toroidally-averaged) potential $\Phi$ is a flux function $\Phi = \Phi(\psi)$, the equilibrium $\ExB$ advection of a flute structure $f$ reads $\partial_t f + \Omega_\zeta^0\partial_\zeta f = 0$, with $\Omega_\zeta^0 = -\Phi'(\psi)$ the rotation of the field-line label. In the laboratory frame, a flute structure therefore oscillates at the Doppler frequency $\omega_D = -n\Omega_\zeta^0 = k_yV_\ell$, with $V_\ell(\psi)$ given by Eq.~(\ref{eq:frames}). We define the frame of velocity $V_\ell$ as the \textit{local} frame, in which a structure without intrinsic frequency is at rest on every flux surface and the Doppler shift depends only on $k_y$ and on the flux surface. In steep H-mode pedestals, however, poloidal asymmetries develop and $\Phi = \Phi(\psi,\theta_s)$. The advection then becomes $\partial_t f + \Omega_\zeta(\theta_s)\,\partial_\zeta f + (\bm V\cdot\nabla\psi)\,\partial_\psi|_{\theta_s,\xi}f = 0$, with $\bm V$ the axisymmetric $\ExB$ velocity and $\Omega_\zeta(\theta_s) \simeq\Omega_\zeta^0(\theta_s)$. The radial advection term is the radial advection by the axisymmetric flow, which has a small contribution to the Doppler frequency. The rotation of the field-line label is then local in $\theta_s$, and a single frame velocity can no longer remove the Doppler shift at every poloidal position. To account for the poloidal variation of $\Omega_\zeta(\theta_s)$, we introduce the \textit{power-weighted} rotation
\begin{equation}
\label{eq:Ompw}
\begin{aligned}
\Omega_\zeta^{pw}(\psi) = \frac{\oint d\theta_s\,w(\theta_s)\,\Omega_\zeta(\theta_s)}{\oint d\theta_s\,w(\theta_s)}, \quad 
w(\theta_s) = \fs{|\partial_\zeta\tilde\phi(\theta_s,t)|^2},
\end{aligned}
\end{equation}
such that $w$ is the power of the flux-carrying fluctuations.
Because turbulent structures have a finite radial extent, of the order of the radial correlation length $L_r$, the rotation $\Omega_s$ of the \textit{structure} is the average of $\Omega_\zeta^{pw}$ weighted by $C_\phi$, Eq.~(\ref{eq:frames}). 

\textit{How the $\ExB$ shear shapes the local spectrum.} The $\ExB$ shear can either shift the band spectrum, emptying the resonance, or broaden it, acting as a damping. The spectrum at a radius $r$ is made of the structures that cross $r$, which, due to their finite radial extent, sample a range of different flows. In the \textit{rigid} limit, a structure born at $r_0$ (with the intrinsic frequency $\wb_i$) rotates at $\omega = \wb_i + n(k_y)\Omega(r_0)$ in the laboratory frame, with $n(k_y)\Omega = k_yV$ the Doppler shift. It is therefore seen at $r$ at $\wb = \wb_i + n(k_y)[\Omega(r_0) - \Omega(r)]$, i.e. shifted by a Doppler offset $n(k_y)[\Omega(r_0) - \Omega(r)]$. Averaging over the distribution of birth radii that reaches $r$, the spectrum at $r$ (with intrinsic width $W_0$) is shifted to $\wb_0 = \fs{\wb_i}_{r_0} + n(k_y)\fs{\Omega(r_0) - \Omega(r)}_{r_0}$ and broadened to $W^2 = W_0^2 + D_\Omega^2$, being $D_\Omega = n(k_y)\sigma_\Omega$ the Doppler spread and $\sigma_\Omega^2$ the variance of $\Omega(r_0)$ over the birth radii distribution. Since $\fs{\Omega(r_0) - \Omega(r)}_{r_0} \simeq \Omega'(r)\fs{r_0 - r}_{r_0} + \Omega''(r)\fs{(r_0 - r)^2}_{r_0}/2$, the spectrum is shifted on one side of the flow only if the structures reaching $r$ are born mostly on one side, $\fs{r_0 - r}_{r_0}\neq0$. Condition (iii), $\wb_0 > 0$, then requires the structures to come from faster rotation. At an extremum of $\Omega$, the offset has the sign of $\Omega''$, but the structures born there are at rest, such that the resonance is emptied only if those reaching it are born away from it. Expanding around $r$, the Doppler shift and spread are related by $n(k_y)\Omega'(r)\fs{r_0 - r}_{r_0} \simeq a D_\Omega$, with $a = \fs{r_0 - r}_{r_0}/\sigma_r$, $D_\Omega \simeq n(k_y)|\Omega'|\sigma_r$ and $\sigma_r^2 = \fs{(r_0 - \fs{r_0}_{r_0})^2}_{r_0}$. With $\fs{\wb_i}_{r_0}\simeq0$ (an intrinsic frequency small compared with the Doppler shift), conditions (i)--(iii) then yield the requirements stated in the main text, $D_\Omega\gtrsim W_0$, $D_\Omega\gg\nu$ and $a\gtrsim1$. Such an asymmetry, $\fs{r_0 - r}_{r_0}\neq0$, arises when the structures that reach $r$ come mostly from one side of it, e.g. because the turbulence is more intense there or spreads from there into $r$. Moreover, the Doppler shear is not the only way to displace the spectrum: an intrinsic frequency of the turbulence, $\fs{\wb_i}_{r_0} > 0$, can also displace it.

\bibliography{library}

\providecommand{\noopsort}[1]{}\providecommand{\singleletter}[1]{#1}%
\begin{thebibliography}{45}%
\makeatletter
\providecommand \@ifxundefined [1]{%
 \@ifx{#1\undefined}
}%
\providecommand \@ifnum [1]{%
 \ifnum #1\expandafter \@firstoftwo
 \else \expandafter \@secondoftwo
 \fi
}%
\providecommand \@ifx [1]{%
 \ifx #1\expandafter \@firstoftwo
 \else \expandafter \@secondoftwo
 \fi
}%
\providecommand \natexlab [1]{#1}%
\providecommand \enquote  [1]{``#1''}%
\providecommand \bibnamefont  [1]{#1}%
\providecommand \bibfnamefont [1]{#1}%
\providecommand \citenamefont [1]{#1}%
\providecommand \href@noop [0]{\@secondoftwo}%
\providecommand \href [0]{\begingroup \@sanitize@url \@href}%
\providecommand \@href[1]{\@@startlink{#1}\@@href}%
\providecommand \@@href[1]{\endgroup#1\@@endlink}%
\providecommand \@sanitize@url [0]{\catcode `\\12\catcode `\$12\catcode `\&12\catcode `\#12\catcode `\^12\catcode `\_12\catcode `\%12\relax}%
\providecommand \@@startlink[1]{}%
\providecommand \@@endlink[0]{}%
\providecommand \url  [0]{\begingroup\@sanitize@url \@url }%
\providecommand \@url [1]{\endgroup\@href {#1}{\urlprefix }}%
\providecommand \urlprefix  [0]{URL }%
\providecommand \Eprint [0]{\href }%
\providecommand \doibase [0]{https://doi.org/}%
\providecommand \selectlanguage [0]{\@gobble}%
\providecommand \bibinfo  [0]{\@secondoftwo}%
\providecommand \bibfield  [0]{\@secondoftwo}%
\providecommand \translation [1]{[#1]}%
\providecommand \BibitemOpen [0]{}%
\providecommand \bibitemStop [0]{}%
\providecommand \bibitemNoStop [0]{.\EOS\space}%
\providecommand \EOS [0]{\spacefactor3000\relax}%
\providecommand \BibitemShut  [1]{\csname bibitem#1\endcsname}%
\let\auto@bib@innerbib\@empty
\bibitem [{\citenamefont {Wagner}\ \emph {et~al.}(1982)\citenamefont {Wagner} \emph {et~al.}}]{wagner1982}%
  \BibitemOpen
  \bibfield  {author} {\bibinfo {author} {\bibfnamefont {F.}~\bibnamefont {Wagner}} \emph {et~al.},\ }\bibfield  {title} {\bibinfo {title} {Regime of improved confinement and high beta in neutral-beam-heated divertor discharges of the {ASDEX} tokamak},\ }\href {https://doi.org/10.1103/PhysRevLett.49.1408} {\bibfield  {journal} {\bibinfo  {journal} {Phys. Rev. Lett.}\ }\textbf {\bibinfo {volume} {49}},\ \bibinfo {pages} {1408} (\bibinfo {year} {1982})}\BibitemShut {NoStop}%
\bibitem [{\citenamefont {Burrell}(1997)}]{burrell1997}%
  \BibitemOpen
  \bibfield  {author} {\bibinfo {author} {\bibfnamefont {K.~H.}\ \bibnamefont {Burrell}},\ }\bibfield  {title} {\bibinfo {title} {Effects of {E}$\times${B} velocity shear and magnetic shear on turbulence and transport in magnetic confinement devices},\ }\href {https://doi.org/10.1063/1.872367} {\bibfield  {journal} {\bibinfo  {journal} {Phys. Plasmas}\ }\textbf {\bibinfo {volume} {4}},\ \bibinfo {pages} {1499} (\bibinfo {year} {1997})}\BibitemShut {NoStop}%
\bibitem [{\citenamefont {Terry}(2000)}]{terry2000}%
  \BibitemOpen
  \bibfield  {author} {\bibinfo {author} {\bibfnamefont {P.~W.}\ \bibnamefont {Terry}},\ }\bibfield  {title} {\bibinfo {title} {Suppression of turbulence and transport by sheared flow},\ }\href@noop {} {\bibfield  {journal} {\bibinfo  {journal} {Rev. Mod. Phys.}\ }\textbf {\bibinfo {volume} {72}},\ \bibinfo {pages} {109} (\bibinfo {year} {2000})}\BibitemShut {NoStop}%
\bibitem [{\citenamefont {Kotschenreuther}\ \emph {et~al.}(1995)\citenamefont {Kotschenreuther}, \citenamefont {Dorland}, \citenamefont {Beer},\ and\ \citenamefont {Hammett}}]{kotschenreuther1995}%
  \BibitemOpen
  \bibfield  {author} {\bibinfo {author} {\bibfnamefont {M.}~\bibnamefont {Kotschenreuther}}, \bibinfo {author} {\bibfnamefont {W.}~\bibnamefont {Dorland}}, \bibinfo {author} {\bibfnamefont {M.~A.}\ \bibnamefont {Beer}},\ and\ \bibinfo {author} {\bibfnamefont {G.~W.}\ \bibnamefont {Hammett}},\ }\bibfield  {title} {\bibinfo {title} {Quantitative predictions of tokamak energy confinement from first-principles simulations with kinetic effects},\ }\href {https://doi.org/10.1063/1.871261} {\bibfield  {journal} {\bibinfo  {journal} {Phys. Plasmas}\ }\textbf {\bibinfo {volume} {2}},\ \bibinfo {pages} {2381} (\bibinfo {year} {1995})}\BibitemShut {NoStop}%
\bibitem [{\citenamefont {Doyle}\ \emph {et~al.}(2007)\citenamefont {Doyle} \emph {et~al.}}]{doyle2007}%
  \BibitemOpen
  \bibfield  {author} {\bibinfo {author} {\bibfnamefont {E.~J.}\ \bibnamefont {Doyle}} \emph {et~al.},\ }\bibfield  {title} {\bibinfo {title} {Chapter 2: Plasma confinement and transport},\ }\href {https://doi.org/10.1088/0029-5515/47/6/S02} {\bibfield  {journal} {\bibinfo  {journal} {Nucl. Fusion}\ }\textbf {\bibinfo {volume} {47}},\ \bibinfo {pages} {S18} (\bibinfo {year} {2007})}\BibitemShut {NoStop}%
\bibitem [{\citenamefont {Snyder}\ \emph {et~al.}(2009)\citenamefont {Snyder}, \citenamefont {Groebner}, \citenamefont {Leonard}, \citenamefont {Osborne},\ and\ \citenamefont {Wilson}}]{snyder2009}%
  \BibitemOpen
  \bibfield  {author} {\bibinfo {author} {\bibfnamefont {P.~B.}\ \bibnamefont {Snyder}}, \bibinfo {author} {\bibfnamefont {R.~J.}\ \bibnamefont {Groebner}}, \bibinfo {author} {\bibfnamefont {A.~W.}\ \bibnamefont {Leonard}}, \bibinfo {author} {\bibfnamefont {T.~H.}\ \bibnamefont {Osborne}},\ and\ \bibinfo {author} {\bibfnamefont {H.~R.}\ \bibnamefont {Wilson}},\ }\bibfield  {title} {\bibinfo {title} {Development and validation of a predictive model for the pedestal height},\ }\href {https://doi.org/10.1063/1.3122146} {\bibfield  {journal} {\bibinfo  {journal} {Phys. Plasmas}\ }\textbf {\bibinfo {volume} {16}},\ \bibinfo {pages} {056118} (\bibinfo {year} {2009})}\BibitemShut {NoStop}%
\bibitem [{\citenamefont {Federici}\ \emph {et~al.}(2019)\citenamefont {Federici}, \citenamefont {Bachmann}, \citenamefont {Barucca} \emph {et~al.}}]{federici2019}%
  \BibitemOpen
  \bibfield  {author} {\bibinfo {author} {\bibfnamefont {G.}~\bibnamefont {Federici}}, \bibinfo {author} {\bibfnamefont {C.}~\bibnamefont {Bachmann}}, \bibinfo {author} {\bibfnamefont {L.}~\bibnamefont {Barucca}}, \emph {et~al.},\ }\bibfield  {title} {\bibinfo {title} {Overview of the {DEMO} staged design approach in {Europe}},\ }\href {https://doi.org/10.1088/1741-4326/ab1178} {\bibfield  {journal} {\bibinfo  {journal} {Nucl. Fusion}\ }\textbf {\bibinfo {volume} {59}},\ \bibinfo {pages} {066013} (\bibinfo {year} {2019})}\BibitemShut {NoStop}%
\bibitem [{\citenamefont {Sorbom}\ \emph {et~al.}(2015)\citenamefont {Sorbom}, \citenamefont {Ball}, \citenamefont {Palmer} \emph {et~al.}}]{sorbom2015}%
  \BibitemOpen
  \bibfield  {author} {\bibinfo {author} {\bibfnamefont {B.~N.}\ \bibnamefont {Sorbom}}, \bibinfo {author} {\bibfnamefont {J.}~\bibnamefont {Ball}}, \bibinfo {author} {\bibfnamefont {T.~R.}\ \bibnamefont {Palmer}}, \emph {et~al.},\ }\bibfield  {title} {\bibinfo {title} {{ARC}: A compact, high-field, fusion nuclear science facility and demonstration power plant with demountable magnets},\ }\href {https://doi.org/10.1016/j.fusengdes.2015.07.008} {\bibfield  {journal} {\bibinfo  {journal} {Fusion Eng. Des.}\ }\textbf {\bibinfo {volume} {100}},\ \bibinfo {pages} {378} (\bibinfo {year} {2015})}\BibitemShut {NoStop}%
\bibitem [{\citenamefont {Doyle}\ \emph {et~al.}(1991)\citenamefont {Doyle}, \citenamefont {Groebner}, \citenamefont {Burrell}, \citenamefont {Gohil} \emph {et~al.}}]{doyle1991}%
  \BibitemOpen
  \bibfield  {author} {\bibinfo {author} {\bibfnamefont {E.~J.}\ \bibnamefont {Doyle}}, \bibinfo {author} {\bibfnamefont {R.~J.}\ \bibnamefont {Groebner}}, \bibinfo {author} {\bibfnamefont {K.~H.}\ \bibnamefont {Burrell}}, \bibinfo {author} {\bibfnamefont {P.}~\bibnamefont {Gohil}}, \emph {et~al.},\ }\bibfield  {title} {\bibinfo {title} {Modifications in turbulence and edge electric fields at the {L--H} transition in the {DIII-D} tokamak},\ }\href {https://doi.org/10.1063/1.859597} {\bibfield  {journal} {\bibinfo  {journal} {Phys. Fluids B}\ }\textbf {\bibinfo {volume} {3}},\ \bibinfo {pages} {2300} (\bibinfo {year} {1991})}\BibitemShut {NoStop}%
\bibitem [{\citenamefont {Conway}\ \emph {et~al.}(2011)\citenamefont {Conway}, \citenamefont {Angioni}, \citenamefont {Ryter}, \citenamefont {Sauter} \emph {et~al.}}]{conway2011}%
  \BibitemOpen
  \bibfield  {author} {\bibinfo {author} {\bibfnamefont {G.~D.}\ \bibnamefont {Conway}}, \bibinfo {author} {\bibfnamefont {C.}~\bibnamefont {Angioni}}, \bibinfo {author} {\bibfnamefont {F.}~\bibnamefont {Ryter}}, \bibinfo {author} {\bibfnamefont {P.}~\bibnamefont {Sauter}}, \emph {et~al.},\ }\bibfield  {title} {\bibinfo {title} {Mean and oscillating plasma flows and turbulence interactions across the {L--H} confinement transition},\ }\href {https://doi.org/10.1103/PhysRevLett.106.065001} {\bibfield  {journal} {\bibinfo  {journal} {Phys. Rev. Lett.}\ }\textbf {\bibinfo {volume} {106}},\ \bibinfo {pages} {065001} (\bibinfo {year} {2011})}\BibitemShut {NoStop}%
\bibitem [{\citenamefont {Boedo}\ \emph {et~al.}(2000)\citenamefont {Boedo} \emph {et~al.}}]{boedo2000b}%
  \BibitemOpen
  \bibfield  {author} {\bibinfo {author} {\bibfnamefont {J.~A.}\ \bibnamefont {Boedo}} \emph {et~al.},\ }\bibfield  {title} {\bibinfo {title} {Suppression of temperature fluctuations and energy barrier generation by velocity shear},\ }\href {https://doi.org/10.1103/PhysRevLett.84.2630} {\bibfield  {journal} {\bibinfo  {journal} {Phys. Rev. Lett.}\ }\textbf {\bibinfo {volume} {84}},\ \bibinfo {pages} {2630} (\bibinfo {year} {2000})}\BibitemShut {NoStop}%
\bibitem [{\citenamefont {Tynan}\ \emph {et~al.}(1994)\citenamefont {Tynan} \emph {et~al.}}]{tynan1994}%
  \BibitemOpen
  \bibfield  {author} {\bibinfo {author} {\bibfnamefont {G.~R.}\ \bibnamefont {Tynan}} \emph {et~al.},\ }\bibfield  {title} {\bibinfo {title} {Turbulent edge transport in the {PBX-M} high confinement mode},\ }\href {https://doi.org/10.1063/1.870916} {\bibfield  {journal} {\bibinfo  {journal} {Phys. Plasmas}\ }\textbf {\bibinfo {volume} {1}},\ \bibinfo {pages} {3301} (\bibinfo {year} {1994})}\BibitemShut {NoStop}%
\bibitem [{\citenamefont {Moyer}\ \emph {et~al.}(1995)\citenamefont {Moyer} \emph {et~al.}}]{moyer1995}%
  \BibitemOpen
  \bibfield  {author} {\bibinfo {author} {\bibfnamefont {R.~A.}\ \bibnamefont {Moyer}} \emph {et~al.},\ }\bibfield  {title} {\bibinfo {title} {Beyond paradigm: Turbulence, transport, and the origin of the radial electric field in low to high confinement mode transitions in the {DIII-D} tokamak},\ }\href {https://doi.org/10.1063/1.871263} {\bibfield  {journal} {\bibinfo  {journal} {Phys. Plasmas}\ }\textbf {\bibinfo {volume} {2}},\ \bibinfo {pages} {2397} (\bibinfo {year} {1995})}\BibitemShut {NoStop}%
\bibitem [{\citenamefont {Carter}\ and\ \citenamefont {Maggs}(2009)}]{carter2009}%
  \BibitemOpen
  \bibfield  {author} {\bibinfo {author} {\bibfnamefont {T.~A.}\ \bibnamefont {Carter}}\ and\ \bibinfo {author} {\bibfnamefont {J.~E.}\ \bibnamefont {Maggs}},\ }\bibfield  {title} {\bibinfo {title} {Modifications of turbulence and turbulent transport associated with a bias-induced confinement transition in the {Large Plasma Device}},\ }\href {https://doi.org/10.1063/1.3059410} {\bibfield  {journal} {\bibinfo  {journal} {Phys. Plasmas}\ }\textbf {\bibinfo {volume} {16}},\ \bibinfo {pages} {012304} (\bibinfo {year} {2009})}\BibitemShut {NoStop}%
\bibitem [{\citenamefont {Schaffner}\ \emph {et~al.}(2012)\citenamefont {Schaffner} \emph {et~al.}}]{schaffner2012}%
  \BibitemOpen
  \bibfield  {author} {\bibinfo {author} {\bibfnamefont {D.~A.}\ \bibnamefont {Schaffner}} \emph {et~al.},\ }\bibfield  {title} {\bibinfo {title} {Modification of turbulent transport with continuous variation of flow shear in the {Large Plasma Device}},\ }\href {https://doi.org/10.1103/PhysRevLett.109.135002} {\bibfield  {journal} {\bibinfo  {journal} {Phys. Rev. Lett.}\ }\textbf {\bibinfo {volume} {109}},\ \bibinfo {pages} {135002} (\bibinfo {year} {2012})}\BibitemShut {NoStop}%
\bibitem [{\citenamefont {Kobayashi}\ \emph {et~al.}(2017)\citenamefont {Kobayashi} \emph {et~al.}}]{kobayashi2017}%
  \BibitemOpen
  \bibfield  {author} {\bibinfo {author} {\bibfnamefont {T.}~\bibnamefont {Kobayashi}} \emph {et~al.},\ }\bibfield  {title} {\bibinfo {title} {Turbulent transport reduction induced by transition on radial electric field shear and curvature through amplitude and cross-phase in torus plasma},\ }\href {https://doi.org/10.1038/s41598-017-14821-y} {\bibfield  {journal} {\bibinfo  {journal} {Sci. Rep.}\ }\textbf {\bibinfo {volume} {7}},\ \bibinfo {pages} {14971} (\bibinfo {year} {2017})}\BibitemShut {NoStop}%
\bibitem [{\citenamefont {Biglari}\ \emph {et~al.}(1990)\citenamefont {Biglari}, \citenamefont {Diamond},\ and\ \citenamefont {Terry}}]{biglari1990}%
  \BibitemOpen
  \bibfield  {author} {\bibinfo {author} {\bibfnamefont {H.}~\bibnamefont {Biglari}}, \bibinfo {author} {\bibfnamefont {P.~H.}\ \bibnamefont {Diamond}},\ and\ \bibinfo {author} {\bibfnamefont {P.~W.}\ \bibnamefont {Terry}},\ }\bibfield  {title} {\bibinfo {title} {Influence of sheared poloidal rotation on edge turbulence},\ }\href {https://doi.org/10.1063/1.859529} {\bibfield  {journal} {\bibinfo  {journal} {Phys. Fluids B}\ }\textbf {\bibinfo {volume} {2}},\ \bibinfo {pages} {1} (\bibinfo {year} {1990})}\BibitemShut {NoStop}%
\bibitem [{\citenamefont {Hahm}\ and\ \citenamefont {Burrell}(1995)}]{hahm1995}%
  \BibitemOpen
  \bibfield  {author} {\bibinfo {author} {\bibfnamefont {T.~S.}\ \bibnamefont {Hahm}}\ and\ \bibinfo {author} {\bibfnamefont {K.~H.}\ \bibnamefont {Burrell}},\ }\bibfield  {title} {\bibinfo {title} {Flow shear induced fluctuation suppression in finite aspect ratio shaped tokamak plasma},\ }\href {https://doi.org/10.1063/1.871313} {\bibfield  {journal} {\bibinfo  {journal} {Phys. Plasmas}\ }\textbf {\bibinfo {volume} {2}},\ \bibinfo {pages} {1648} (\bibinfo {year} {1995})}\BibitemShut {NoStop}%
\bibitem [{\citenamefont {Diamond}\ \emph {et~al.}(2005)\citenamefont {Diamond}, \citenamefont {Itoh}, \citenamefont {Itoh},\ and\ \citenamefont {Hahm}}]{diamond2005}%
  \BibitemOpen
  \bibfield  {author} {\bibinfo {author} {\bibfnamefont {P.~H.}\ \bibnamefont {Diamond}}, \bibinfo {author} {\bibfnamefont {S.-I.}\ \bibnamefont {Itoh}}, \bibinfo {author} {\bibfnamefont {K.}~\bibnamefont {Itoh}},\ and\ \bibinfo {author} {\bibfnamefont {T.~S.}\ \bibnamefont {Hahm}},\ }\bibfield  {title} {\bibinfo {title} {Zonal flows in plasma---a review},\ }\href {https://doi.org/10.1088/0741-3335/47/5/R01} {\bibfield  {journal} {\bibinfo  {journal} {Plasma Phys. Control. Fusion}\ }\textbf {\bibinfo {volume} {47}},\ \bibinfo {pages} {R35} (\bibinfo {year} {2005})}\BibitemShut {NoStop}%
\bibitem [{\citenamefont {Kim}\ \emph {et~al.}(2004)\citenamefont {Kim}, \citenamefont {Diamond},\ and\ \citenamefont {Hahm}}]{kim2004}%
  \BibitemOpen
  \bibfield  {author} {\bibinfo {author} {\bibfnamefont {E.}~\bibnamefont {Kim}}, \bibinfo {author} {\bibfnamefont {P.~H.}\ \bibnamefont {Diamond}},\ and\ \bibinfo {author} {\bibfnamefont {T.~S.}\ \bibnamefont {Hahm}},\ }\bibfield  {title} {\bibinfo {title} {Transport reduction by shear flows in dynamical models},\ }\href {https://doi.org/10.1063/1.1783315} {\bibfield  {journal} {\bibinfo  {journal} {Phys. Plasmas}\ }\textbf {\bibinfo {volume} {11}},\ \bibinfo {pages} {4554} (\bibinfo {year} {2004})}\BibitemShut {NoStop}%
\bibitem [{\citenamefont {Singh}\ \emph {et~al.}(2025)\citenamefont {Singh}, \citenamefont {Diamond},\ and\ \citenamefont {Marinoni}}]{singh2025}%
  \BibitemOpen
  \bibfield  {author} {\bibinfo {author} {\bibfnamefont {R.}~\bibnamefont {Singh}}, \bibinfo {author} {\bibfnamefont {P.~H.}\ \bibnamefont {Diamond}},\ and\ \bibinfo {author} {\bibfnamefont {A.}~\bibnamefont {Marinoni}},\ }\href {https://doi.org/10.1088/1741-4326/ad9ea0} {\bibfield  {journal} {\bibinfo  {journal} {Nucl. Fusion}\ }\textbf {\bibinfo {volume} {65}},\ \bibinfo {pages} {026016} (\bibinfo {year} {2025})}\BibitemShut {NoStop}%
\bibitem [{\citenamefont {Shi}(2017)}]{shi2017}%
  \BibitemOpen
  \bibfield  {author} {\bibinfo {author} {\bibfnamefont {E.~L.}\ \bibnamefont {Shi}},\ }\emph {\bibinfo {title} {Gyrokinetic continuum simulation of turbulence in open-field-line plasmas}},\ \href@noop {} {Ph.D. thesis},\ \bibinfo  {school} {Princeton University} (\bibinfo {year} {2017}),\ \bibinfo {note} {arXiv:1708.07283}\BibitemShut {NoStop}%
\bibitem [{\citenamefont {Kinsey}\ \emph {et~al.}(2005)\citenamefont {Kinsey}, \citenamefont {Waltz},\ and\ \citenamefont {Candy}}]{kinsey2005}%
  \BibitemOpen
  \bibfield  {author} {\bibinfo {author} {\bibfnamefont {J.~E.}\ \bibnamefont {Kinsey}}, \bibinfo {author} {\bibfnamefont {R.~E.}\ \bibnamefont {Waltz}},\ and\ \bibinfo {author} {\bibfnamefont {J.}~\bibnamefont {Candy}},\ }\bibfield  {title} {\bibinfo {title} {Nonlinear gyrokinetic turbulence simulations of {E}$\times${B} shear quenching of transport},\ }\href {https://doi.org/10.1063/1.1920327} {\bibfield  {journal} {\bibinfo  {journal} {Phys. Plasmas}\ }\textbf {\bibinfo {volume} {12}},\ \bibinfo {pages} {062302} (\bibinfo {year} {2005})}\BibitemShut {NoStop}%
\bibitem [{\citenamefont {Staebler}\ \emph {et~al.}(2013)\citenamefont {Staebler}, \citenamefont {Waltz}, \citenamefont {Candy},\ and\ \citenamefont {Kinsey}}]{staebler2013}%
  \BibitemOpen
  \bibfield  {author} {\bibinfo {author} {\bibfnamefont {G.~M.}\ \bibnamefont {Staebler}}, \bibinfo {author} {\bibfnamefont {R.~E.}\ \bibnamefont {Waltz}}, \bibinfo {author} {\bibfnamefont {J.}~\bibnamefont {Candy}},\ and\ \bibinfo {author} {\bibfnamefont {J.~E.}\ \bibnamefont {Kinsey}},\ }\bibfield  {title} {\bibinfo {title} {New paradigm for suppression of gyrokinetic turbulence by velocity shear},\ }\href {https://doi.org/10.1103/PhysRevLett.110.055003} {\bibfield  {journal} {\bibinfo  {journal} {Phys. Rev. Lett.}\ }\textbf {\bibinfo {volume} {110}},\ \bibinfo {pages} {055003} (\bibinfo {year} {2013})}\BibitemShut {NoStop}%
\bibitem [{\citenamefont {Ware}\ \emph {et~al.}(1996)\citenamefont {Ware}, \citenamefont {Terry}, \citenamefont {Diamond},\ and\ \citenamefont {Carreras}}]{ware1996}%
  \BibitemOpen
  \bibfield  {author} {\bibinfo {author} {\bibfnamefont {A.~S.}\ \bibnamefont {Ware}}, \bibinfo {author} {\bibfnamefont {P.~W.}\ \bibnamefont {Terry}}, \bibinfo {author} {\bibfnamefont {P.~H.}\ \bibnamefont {Diamond}},\ and\ \bibinfo {author} {\bibfnamefont {B.~A.}\ \bibnamefont {Carreras}},\ }\bibfield  {title} {\bibinfo {title} {Transport reduction via shear flow modification of the cross phase},\ }\href {https://doi.org/10.1088/0741-3335/38/8/034} {\bibfield  {journal} {\bibinfo  {journal} {Plasma Phys. Control. Fusion}\ }\textbf {\bibinfo {volume} {38}},\ \bibinfo {pages} {1343} (\bibinfo {year} {1996})}\BibitemShut {NoStop}%
\bibitem [{\citenamefont {Terry}\ \emph {et~al.}(2001)\citenamefont {Terry}, \citenamefont {Newman},\ and\ \citenamefont {Ware}}]{terry2001}%
  \BibitemOpen
  \bibfield  {author} {\bibinfo {author} {\bibfnamefont {P.~W.}\ \bibnamefont {Terry}}, \bibinfo {author} {\bibfnamefont {D.~E.}\ \bibnamefont {Newman}},\ and\ \bibinfo {author} {\bibfnamefont {A.~S.}\ \bibnamefont {Ware}},\ }\bibfield  {title} {\bibinfo {title} {Suppression of transport cross phase by strongly sheared flow},\ }\href {https://doi.org/10.1103/PhysRevLett.87.185001} {\bibfield  {journal} {\bibinfo  {journal} {Phys. Rev. Lett.}\ }\textbf {\bibinfo {volume} {87}},\ \bibinfo {pages} {185001} (\bibinfo {year} {2001})}\BibitemShut {NoStop}%
\bibitem [{\citenamefont {Kim}\ and\ \citenamefont {Diamond}(2003)}]{kim2003}%
  \BibitemOpen
  \bibfield  {author} {\bibinfo {author} {\bibfnamefont {E.}~\bibnamefont {Kim}}\ and\ \bibinfo {author} {\bibfnamefont {P.~H.}\ \bibnamefont {Diamond}},\ }\bibfield  {title} {\bibinfo {title} {Effect of mean flow shear on cross phase and transport reconsidered},\ }\href {https://doi.org/10.1103/PhysRevLett.91.075001} {\bibfield  {journal} {\bibinfo  {journal} {Phys. Rev. Lett.}\ }\textbf {\bibinfo {volume} {91}},\ \bibinfo {pages} {075001} (\bibinfo {year} {2003})}\BibitemShut {NoStop}%
\bibitem [{\citenamefont {Garbet}\ \emph {et~al.}(1994)\citenamefont {Garbet}, \citenamefont {Laurent}, \citenamefont {Samain},\ and\ \citenamefont {Chinardet}}]{garbet1994}%
  \BibitemOpen
  \bibfield  {author} {\bibinfo {author} {\bibfnamefont {X.}~\bibnamefont {Garbet}}, \bibinfo {author} {\bibfnamefont {L.}~\bibnamefont {Laurent}}, \bibinfo {author} {\bibfnamefont {A.}~\bibnamefont {Samain}},\ and\ \bibinfo {author} {\bibfnamefont {J.}~\bibnamefont {Chinardet}},\ }\bibfield  {title} {\bibinfo {title} {Radial propagation of turbulence in tokamaks},\ }\href {https://doi.org/10.1088/0029-5515/34/7/I04} {\bibfield  {journal} {\bibinfo  {journal} {Nucl. Fusion}\ }\textbf {\bibinfo {volume} {34}},\ \bibinfo {pages} {963} (\bibinfo {year} {1994})}\BibitemShut {NoStop}%
\bibitem [{\citenamefont {Hahm}\ \emph {et~al.}(2004)\citenamefont {Hahm}, \citenamefont {Diamond}, \citenamefont {Lin}, \citenamefont {Itoh},\ and\ \citenamefont {Itoh}}]{hahm2004}%
  \BibitemOpen
  \bibfield  {author} {\bibinfo {author} {\bibfnamefont {T.~S.}\ \bibnamefont {Hahm}}, \bibinfo {author} {\bibfnamefont {P.~H.}\ \bibnamefont {Diamond}}, \bibinfo {author} {\bibfnamefont {Z.}~\bibnamefont {Lin}}, \bibinfo {author} {\bibfnamefont {K.}~\bibnamefont {Itoh}},\ and\ \bibinfo {author} {\bibfnamefont {S.-I.}\ \bibnamefont {Itoh}},\ }\bibfield  {title} {\bibinfo {title} {Turbulence spreading into the linearly stable zone and transport scaling},\ }\href {https://doi.org/10.1088/0741-3335/46/5A/036} {\bibfield  {journal} {\bibinfo  {journal} {Plasma Phys. Control. Fusion}\ }\textbf {\bibinfo {volume} {46}},\ \bibinfo {pages} {A323} (\bibinfo {year} {2004})}\BibitemShut {NoStop}%
\bibitem [{\citenamefont {G{\"u}rcan}\ \emph {et~al.}(2005)\citenamefont {G{\"u}rcan}, \citenamefont {Diamond}, \citenamefont {Hahm},\ and\ \citenamefont {Lin}}]{gurcan2005}%
  \BibitemOpen
  \bibfield  {author} {\bibinfo {author} {\bibfnamefont {{\"O}.~D.}\ \bibnamefont {G{\"u}rcan}}, \bibinfo {author} {\bibfnamefont {P.~H.}\ \bibnamefont {Diamond}}, \bibinfo {author} {\bibfnamefont {T.~S.}\ \bibnamefont {Hahm}},\ and\ \bibinfo {author} {\bibfnamefont {Z.}~\bibnamefont {Lin}},\ }\bibfield  {title} {\bibinfo {title} {Dynamics of turbulence spreading in magnetically confined plasmas},\ }\href {https://doi.org/10.1063/1.1853385} {\bibfield  {journal} {\bibinfo  {journal} {Phys. Plasmas}\ }\textbf {\bibinfo {volume} {12}},\ \bibinfo {pages} {032303} (\bibinfo {year} {2005})}\BibitemShut {NoStop}%
\bibitem [{\citenamefont {Chu}\ \emph {et~al.}(2022)\citenamefont {Chu}, \citenamefont {Diamond},\ and\ \citenamefont {Guo}}]{chu2022}%
  \BibitemOpen
  \bibfield  {author} {\bibinfo {author} {\bibfnamefont {X.}~\bibnamefont {Chu}}, \bibinfo {author} {\bibfnamefont {P.~H.}\ \bibnamefont {Diamond}},\ and\ \bibinfo {author} {\bibfnamefont {Z.~B.}\ \bibnamefont {Guo}},\ }\bibfield  {title} {\bibinfo {title} {{SOL} width broadening by spreading of pedestal turbulence},\ }\href {https://doi.org/10.1088/1741-4326/ac4f9f} {\bibfield  {journal} {\bibinfo  {journal} {Nucl. Fusion}\ }\textbf {\bibinfo {volume} {62}},\ \bibinfo {pages} {066021} (\bibinfo {year} {2022})}\BibitemShut {NoStop}%
\bibitem [{\citenamefont {Rodriguez-Fernandez}\ \emph {et~al.}(2020)\citenamefont {Rodriguez-Fernandez}, \citenamefont {Howard}, \citenamefont {Greenwald}, \citenamefont {Creely} \emph {et~al.}}]{rodriguezfernandez2020}%
  \BibitemOpen
  \bibfield  {author} {\bibinfo {author} {\bibfnamefont {P.}~\bibnamefont {Rodriguez-Fernandez}}, \bibinfo {author} {\bibfnamefont {N.~T.}\ \bibnamefont {Howard}}, \bibinfo {author} {\bibfnamefont {M.~J.}\ \bibnamefont {Greenwald}}, \bibinfo {author} {\bibfnamefont {A.~J.}\ \bibnamefont {Creely}}, \emph {et~al.},\ }\bibfield  {title} {\bibinfo {title} {Predictions of core plasma performance for the {SPARC} tokamak},\ }\href {https://doi.org/10.1017/S0022377820001075} {\bibfield  {journal} {\bibinfo  {journal} {J. Plasma Phys.}\ }\textbf {\bibinfo {volume} {86}},\ \bibinfo {pages} {865860503} (\bibinfo {year} {2020})}\BibitemShut {NoStop}%
\bibitem [{\citenamefont {Kinsey}\ \emph {et~al.}(2011)\citenamefont {Kinsey}, \citenamefont {Staebler}, \citenamefont {Candy}, \citenamefont {Waltz},\ and\ \citenamefont {Budny}}]{kinsey2011}%
  \BibitemOpen
  \bibfield  {author} {\bibinfo {author} {\bibfnamefont {J.~E.}\ \bibnamefont {Kinsey}}, \bibinfo {author} {\bibfnamefont {G.~M.}\ \bibnamefont {Staebler}}, \bibinfo {author} {\bibfnamefont {J.}~\bibnamefont {Candy}}, \bibinfo {author} {\bibfnamefont {R.~E.}\ \bibnamefont {Waltz}},\ and\ \bibinfo {author} {\bibfnamefont {R.~V.}\ \bibnamefont {Budny}},\ }\bibfield  {title} {\bibinfo {title} {{ITER} predictions using the {GYRO} verified and experimentally validated trapped gyro-{Landau} fluid transport model},\ }\href {https://doi.org/10.1088/0029-5515/51/8/083001} {\bibfield  {journal} {\bibinfo  {journal} {Nucl. Fusion}\ }\textbf {\bibinfo {volume} {51}},\ \bibinfo {pages} {083001} (\bibinfo {year} {2011})}\BibitemShut {NoStop}%
\bibitem [{\citenamefont {Plank}\ \emph {et~al.}(2023)\citenamefont {Plank}, \citenamefont {Brida}, \citenamefont {Conway}, \citenamefont {Happel}, \citenamefont {Hubbard}, \citenamefont {P{\"u}tterich}, \citenamefont {Angioni}, \citenamefont {Cavedon}, \citenamefont {Dux}, \citenamefont {Eich} \emph {et~al.}}]{plank2023}%
  \BibitemOpen
  \bibfield  {author} {\bibinfo {author} {\bibfnamefont {U.}~\bibnamefont {Plank}}, \bibinfo {author} {\bibfnamefont {D.}~\bibnamefont {Brida}}, \bibinfo {author} {\bibfnamefont {G.~D.}\ \bibnamefont {Conway}}, \bibinfo {author} {\bibfnamefont {T.}~\bibnamefont {Happel}}, \bibinfo {author} {\bibfnamefont {A.~E.}\ \bibnamefont {Hubbard}}, \bibinfo {author} {\bibfnamefont {T.}~\bibnamefont {P{\"u}tterich}}, \bibinfo {author} {\bibfnamefont {C.}~\bibnamefont {Angioni}}, \bibinfo {author} {\bibfnamefont {M.}~\bibnamefont {Cavedon}}, \bibinfo {author} {\bibfnamefont {R.}~\bibnamefont {Dux}}, \bibinfo {author} {\bibfnamefont {T.}~\bibnamefont {Eich}}, \emph {et~al.},\ }\bibfield  {title} {\bibinfo {title} {Experimental study of the edge radial electric field in different drift configurations and its role in the access to {H}-mode at {ASDEX} {Upgrade}},\ }\href@noop {} {\bibfield  {journal} {\bibinfo  {journal} {Phys. Plasmas}\ }\textbf {\bibinfo {volume} {30}},\ \bibinfo {pages} {042513} (\bibinfo {year} {2023})}\BibitemShut {NoStop}%
\bibitem [{\citenamefont {Frei}\ \emph {et~al.}(2026{\natexlab{a}})\citenamefont {Frei}, \citenamefont {Bilato}, \citenamefont {Grover}, \citenamefont {Zholobenko}, \citenamefont {Angioni}, \citenamefont {Bergmann}, \citenamefont {Ulbl},\ and\ \citenamefont {Jenko}}]{frei2026drift}%
  \BibitemOpen
  \bibfield  {author} {\bibinfo {author} {\bibfnamefont {B.~J.}\ \bibnamefont {Frei}}, \bibinfo {author} {\bibfnamefont {R.}~\bibnamefont {Bilato}}, \bibinfo {author} {\bibfnamefont {O.}~\bibnamefont {Grover}}, \bibinfo {author} {\bibfnamefont {W.}~\bibnamefont {Zholobenko}}, \bibinfo {author} {\bibfnamefont {C.}~\bibnamefont {Angioni}}, \bibinfo {author} {\bibfnamefont {M.}~\bibnamefont {Bergmann}}, \bibinfo {author} {\bibfnamefont {P.}~\bibnamefont {Ulbl}},\ and\ \bibinfo {author} {\bibfnamefont {F.}~\bibnamefont {Jenko}},\ }\bibfield  {title} {\bibinfo {title} {First-principles explanation of the drift configuration dependence of the radial electric field and high-confinement access in tokamaks},\ }\href {https://doi.org/10.1103/m911-g6kc} {\bibfield  {journal} {\bibinfo  {journal} {Phys. Rev. Lett.}\ }\textbf {\bibinfo {volume} {137}},\ \bibinfo {pages} {035103} (\bibinfo {year} {2026}{\natexlab{a}})}\BibitemShut {NoStop}%
\bibitem [{\citenamefont {Michels}\ \emph {et~al.}(2021)\citenamefont {Michels}, \citenamefont {Stegmeir}, \citenamefont {Ulbl}, \citenamefont {Jarema},\ and\ \citenamefont {Jenko}}]{michels2021}%
  \BibitemOpen
  \bibfield  {author} {\bibinfo {author} {\bibfnamefont {D.}~\bibnamefont {Michels}}, \bibinfo {author} {\bibfnamefont {A.}~\bibnamefont {Stegmeir}}, \bibinfo {author} {\bibfnamefont {P.}~\bibnamefont {Ulbl}}, \bibinfo {author} {\bibfnamefont {D.}~\bibnamefont {Jarema}},\ and\ \bibinfo {author} {\bibfnamefont {F.}~\bibnamefont {Jenko}},\ }\bibfield  {title} {\bibinfo {title} {{GENE-X}: {A} full-f gyrokinetic turbulence code based on the flux-coordinate independent approach},\ }\href@noop {} {\bibfield  {journal} {\bibinfo  {journal} {Comput. Phys. Commun.}\ }\textbf {\bibinfo {volume} {264}},\ \bibinfo {pages} {107986} (\bibinfo {year} {2021})}\BibitemShut {NoStop}%
\bibitem [{\citenamefont {Frei}\ \emph {et~al.}(2025{\natexlab{a}})\citenamefont {Frei}, \citenamefont {Ulbl}, \citenamefont {Trilaksono},\ and\ \citenamefont {Jenko}}]{frei2025vspec}%
  \BibitemOpen
  \bibfield  {author} {\bibinfo {author} {\bibfnamefont {B.~J.}\ \bibnamefont {Frei}}, \bibinfo {author} {\bibfnamefont {P.}~\bibnamefont {Ulbl}}, \bibinfo {author} {\bibfnamefont {J.}~\bibnamefont {Trilaksono}},\ and\ \bibinfo {author} {\bibfnamefont {F.}~\bibnamefont {Jenko}},\ }\bibfield  {title} {\bibinfo {title} {Spectrally accelerated edge and scrape-off layer gyrokinetic turbulence simulations},\ }\href {https://doi.org/10.1016/j.cpc.2025.109817} {\bibfield  {journal} {\bibinfo  {journal} {Comput. Phys. Commun.}\ }\textbf {\bibinfo {volume} {316}},\ \bibinfo {pages} {109817} (\bibinfo {year} {2025}{\natexlab{a}})}\BibitemShut {NoStop}%
\bibitem [{\citenamefont {Frei}\ \emph {et~al.}(2025{\natexlab{b}})\citenamefont {Frei}, \citenamefont {Ulbl}, \citenamefont {Pitzal}, \citenamefont {Zholobenko},\ and\ \citenamefont {Jenko}}]{frei2025}%
  \BibitemOpen
  \bibfield  {author} {\bibinfo {author} {\bibfnamefont {B.~J.}\ \bibnamefont {Frei}}, \bibinfo {author} {\bibfnamefont {P.}~\bibnamefont {Ulbl}}, \bibinfo {author} {\bibfnamefont {C.}~\bibnamefont {Pitzal}}, \bibinfo {author} {\bibfnamefont {W.}~\bibnamefont {Zholobenko}},\ and\ \bibinfo {author} {\bibfnamefont {F.}~\bibnamefont {Jenko}},\ }\bibfield  {title} {\bibinfo {title} {Turbulence and transport in spectrally accelerated full-f gyrokinetic simulations},\ }\href {https://doi.org/10.1088/1741-4326/ae114a} {\bibfield  {journal} {\bibinfo  {journal} {Nucl. Fusion}\ }\textbf {\bibinfo {volume} {65}},\ \bibinfo {pages} {116026} (\bibinfo {year} {2025}{\natexlab{b}})}\BibitemShut {NoStop}%
\bibitem [{\citenamefont {Frei}\ \emph {et~al.}(2026{\natexlab{b}})\citenamefont {Frei}, \citenamefont {Angioni}, \citenamefont {Lo-Cascio}, \citenamefont {Zholobenko}, \citenamefont {Ulbl}, \citenamefont {Bilato},\ and\ \citenamefont {Jenko}}]{frei2026prelh}%
  \BibitemOpen
  \bibfield  {author} {\bibinfo {author} {\bibfnamefont {B.~J.}\ \bibnamefont {Frei}}, \bibinfo {author} {\bibfnamefont {C.}~\bibnamefont {Angioni}}, \bibinfo {author} {\bibfnamefont {G.}~\bibnamefont {Lo-Cascio}}, \bibinfo {author} {\bibfnamefont {W.}~\bibnamefont {Zholobenko}}, \bibinfo {author} {\bibfnamefont {P.}~\bibnamefont {Ulbl}}, \bibinfo {author} {\bibfnamefont {R.}~\bibnamefont {Bilato}},\ and\ \bibinfo {author} {\bibfnamefont {F.}~\bibnamefont {Jenko}},\ }\bibfield  {title} {\bibinfo {title} {Pre {L--H} transition radial electric field and transport validations of edge and scrape-off layer gyrokinetic simulations at {ASDEX} {Upgrade}},\ }\href {https://doi.org/10.1088/1361-6587/ae9eeb} {\bibfield  {journal} {\bibinfo  {journal} {Plasma Phys. Control. Fusion}\ }\textbf {\bibinfo {volume} {68}},\ \bibinfo {pages} {095007} (\bibinfo {year} {2026}{\natexlab{b}})}\BibitemShut {NoStop}%
\bibitem [{\citenamefont {Powers}(1974)}]{powers1974}%
  \BibitemOpen
  \bibfield  {author} {\bibinfo {author} {\bibfnamefont {E.~J.}\ \bibnamefont {Powers}},\ }\bibfield  {title} {\bibinfo {title} {Spectral techniques for experimental investigation of plasma diffusion due to polychromatic fluctuations},\ }\href {https://doi.org/10.1088/0029-5515/14/5/020} {\bibfield  {journal} {\bibinfo  {journal} {Nucl. Fusion}\ }\textbf {\bibinfo {volume} {14}},\ \bibinfo {pages} {749} (\bibinfo {year} {1974})}\BibitemShut {NoStop}%
\bibitem [{\citenamefont {Creely}\ \emph {et~al.}(2020)\citenamefont {Creely}, \citenamefont {Greenwald}, \citenamefont {Ballinger} \emph {et~al.}}]{creely2020}%
  \BibitemOpen
  \bibfield  {author} {\bibinfo {author} {\bibfnamefont {A.~J.}\ \bibnamefont {Creely}}, \bibinfo {author} {\bibfnamefont {M.~J.}\ \bibnamefont {Greenwald}}, \bibinfo {author} {\bibfnamefont {S.~B.}\ \bibnamefont {Ballinger}}, \emph {et~al.},\ }\bibfield  {title} {\bibinfo {title} {Overview of the {SPARC} tokamak},\ }\href {https://doi.org/10.1017/S0022377820001257} {\bibfield  {journal} {\bibinfo  {journal} {J. Plasma Phys.}\ }\textbf {\bibinfo {volume} {86}},\ \bibinfo {pages} {865860502} (\bibinfo {year} {2020})}\BibitemShut {NoStop}%
\bibitem [{\citenamefont {Hughes}\ \emph {et~al.}(2020)\citenamefont {Hughes}, \citenamefont {Howard}, \citenamefont {Rodriguez-Fernandez}, \citenamefont {Creely} \emph {et~al.}}]{hughes2020}%
  \BibitemOpen
  \bibfield  {author} {\bibinfo {author} {\bibfnamefont {J.~W.}\ \bibnamefont {Hughes}}, \bibinfo {author} {\bibfnamefont {N.~T.}\ \bibnamefont {Howard}}, \bibinfo {author} {\bibfnamefont {P.}~\bibnamefont {Rodriguez-Fernandez}}, \bibinfo {author} {\bibfnamefont {A.~J.}\ \bibnamefont {Creely}}, \emph {et~al.},\ }\bibfield  {title} {\bibinfo {title} {Projections of {H}-mode access and edge pedestal in the {SPARC} tokamak},\ }\href {https://doi.org/10.1017/S0022377820001300} {\bibfield  {journal} {\bibinfo  {journal} {J. Plasma Phys.}\ }\textbf {\bibinfo {volume} {86}},\ \bibinfo {pages} {865860504} (\bibinfo {year} {2020})}\BibitemShut {NoStop}%
\bibitem [{\citenamefont {Zholobenko}\ \emph {et~al.}(2026)\citenamefont {Zholobenko}, \citenamefont {Jenko}, \citenamefont {Zhang}, \citenamefont {Ulbl}, \citenamefont {Eder}, \citenamefont {Stegmeir}, \citenamefont {Angioni},\ and\ \citenamefont {Manz}}]{zholobenko2026}%
  \BibitemOpen
  \bibfield  {author} {\bibinfo {author} {\bibfnamefont {W.}~\bibnamefont {Zholobenko}}, \bibinfo {author} {\bibfnamefont {F.}~\bibnamefont {Jenko}}, \bibinfo {author} {\bibfnamefont {K.}~\bibnamefont {Zhang}}, \bibinfo {author} {\bibfnamefont {P.}~\bibnamefont {Ulbl}}, \bibinfo {author} {\bibfnamefont {K.}~\bibnamefont {Eder}}, \bibinfo {author} {\bibfnamefont {A.}~\bibnamefont {Stegmeir}}, \bibinfo {author} {\bibfnamefont {C.}~\bibnamefont {Angioni}},\ and\ \bibinfo {author} {\bibfnamefont {P.}~\bibnamefont {Manz}},\ }\bibfield  {title} {\bibinfo {title} {Fast turbulence phase transition in a flux-driven global edge-{SOL} simulation of a tokamak plasma},\ }\href {https://doi.org/10.1103/b2s6-b5c1} {\bibfield  {journal} {\bibinfo  {journal} {Phys. Rev. Lett.}\ }\textbf {\bibinfo {volume} {136}},\ \bibinfo {pages} {075101} (\bibinfo {year} {2026})}\BibitemShut {NoStop}%
\bibitem [{\citenamefont {Fischer}\ \emph {et~al.}(2016)\citenamefont {Fischer}, \citenamefont {Bock}, \citenamefont {Dunne}, \citenamefont {Fuchs}, \citenamefont {Giannone}, \citenamefont {Lackner} \emph {et~al.}}]{fischer2016}%
  \BibitemOpen
  \bibfield  {author} {\bibinfo {author} {\bibfnamefont {R.}~\bibnamefont {Fischer}}, \bibinfo {author} {\bibfnamefont {A.}~\bibnamefont {Bock}}, \bibinfo {author} {\bibfnamefont {M.}~\bibnamefont {Dunne}}, \bibinfo {author} {\bibfnamefont {J.~C.}\ \bibnamefont {Fuchs}}, \bibinfo {author} {\bibfnamefont {L.}~\bibnamefont {Giannone}}, \bibinfo {author} {\bibfnamefont {K.}~\bibnamefont {Lackner}}, \emph {et~al.},\ }\bibfield  {title} {\bibinfo {title} {Coupling of the flux diffusion equation with the equilibrium reconstruction at {ASDEX} {Upgrade}},\ }\href {https://doi.org/10.13182/FST15-185} {\bibfield  {journal} {\bibinfo  {journal} {Fusion Sci. Technol.}\ }\textbf {\bibinfo {volume} {69}},\ \bibinfo {pages} {526} (\bibinfo {year} {2016})}\BibitemShut {NoStop}%
\bibitem [{\citenamefont {Dupree}(1966)}]{dupree1966}%
  \BibitemOpen
  \bibfield  {author} {\bibinfo {author} {\bibfnamefont {T.~H.}\ \bibnamefont {Dupree}},\ }\bibfield  {title} {\bibinfo {title} {A perturbation theory for strong plasma turbulence},\ }\href {https://doi.org/10.1063/1.1761932} {\bibfield  {journal} {\bibinfo  {journal} {Phys. Fluids}\ }\textbf {\bibinfo {volume} {9}},\ \bibinfo {pages} {1773} (\bibinfo {year} {1966})}\BibitemShut {NoStop}%
\end{thebibliography}%

\end{document}